\documentclass[sigconf]{acmart}
\AtBeginDocument{%
  }

\usepackage{tabularx}
\usepackage{array}

\newcolumntype{Y}{>{\raggedright\arraybackslash}X}
\newcolumntype{P}[1]{>{\raggedright\arraybackslash}p{#1}}

\copyrightyear{2027}
\acmYear{2027}
\setcopyright{cc}
\setcctype{by}
\acmConference[CHI '27]{Proceedings of the 2027 CHI Conference on Human Factors in Computing Systems}{May 10--14, 2027}{Pittsburgh, PA, USA}
\acmBooktitle{Proceedings of the 2027 CHI Conference on Human Factors in Computing Systems (CHI '27), May 10--14, 2027, Pittsburgh, PA, USA}
\acmDOI{10.1145/3856830.3876818}
\acmISBN{979-8-4007-3071-9/2027/05}

\begin{document}

\title{Who Gets to Decide? Generative AI and Occupational Jurisdiction in UX Practice}

\author{Prakash Shukla}
\email{shukla@ku.edu}
\orcid{0009-0002-7416-1758}
\affiliation{%
  \institution{University of Kansas}
  \city{Lawrence}
  \state{Kansas}
  \country{USA}
}

\author{Diva Smriti}
\email{dsmriti@kennesaw.edu}
\orcid{0000-0001-8959-1975}
\affiliation{%
  \institution{Kennesaw State University}
  \city{Kennesaw}
  \state{Georgia}
  \country{USA}}

\author{Srishti Shekhar Agrawal}
\email{agraw219@purdue.edu}
\orcid{0009-0006-8745-6271} 
\affiliation{%
  \institution{Purdue University}
  \city{West Lafayette}
  \state{Indiana}
  \country{USA}
}

\author{Ali Baigelenov}
\email{a.baigelenov@kimep.kz}
\orcid{0009-0003-6491-1874}
\affiliation{%
  \institution{KIMEP University}
  \city{Almaty}
  \country{Kazakhstan}
}

\author{Phuong Bui}
\email{bui42@purdue.edu}
\orcid{0009-0004-3762-4770}
\affiliation{%
  \institution{Purdue University}
  \city{West Lafayette}
  \state{Indiana}
  \country{USA}
}

\author{Paul C Parsons}
\email{parsonsp@purdue.edu}
\orcid{0000-0002-4179-9686}
\affiliation{%
  \institution{Purdue University}
  \city{West Lafayette}
  \state{Indiana}
  \country{USA}
}

\renewcommand{\shortauthors}{Shukla et al.}

\begin{abstract}
Generative AI enables colleagues across product teams to produce interfaces and prototypes, creating new occasions to negotiate UX occupational roles. Using occupational jurisdiction as a sensitizing lens, we conducted a hybrid thematic analysis of 138 r/UXDesign threads and their comments. Contributors described generated artifacts that opened exploration and others treated as effectively settled before design review. Their accounts distinguish retained approval from practical opportunities to influence a proposal’s premises or secure substantial revision. Contributors questioned whether expanded responsibilities brought recognition and whether review arrangements would receive organizational support. These accounts extend descriptions of blurred occupational boundaries by specifying how similar participation can accompany different opportunities to direct work. They also distinguish assigned review duties from reports or expectations of being held answerable for outcomes. For HCI, the findings motivate evaluating AI-supported workflows through reviewers' scope to redirect decisions and the workload required to do so, alongside the artifacts produced.

\end{abstract}



\maketitle
\raggedbottom
\section{Introduction}
\label{sec:intro}
Generative AI is expanding participation in design and product work. Product managers, engineers, and other stakeholders can use generative tools to produce interfaces and functional prototypes, making it easier to explore and communicate ideas across roles \cite{chenGenUIStudyExploring2025, liVibeCodingProduct2026}. Yet producing a convincing artifact does not settle whether it addresses an appropriate problem, meets users' needs, or should be developed further. Those questions require interpretation and evaluation, supported by opportunities to question proposals and redirect work. As generated artifacts enter product development, a consequential question is how expanded participation changes who can exercise that influence.

For UX practitioners, this question concerns the relationship between their expertise and their organizational role. A colleague's prototype might open a productive conversation about requirements and alternatives. It might also arrive as an effectively settled solution, leaving a designer responsible for refinement while limiting their involvement in the decisions it embodies. Design expertise can remain relevant in both arrangements, but the opportunities to exercise it differ. Understanding GenAI-related changes to UX work therefore requires examining how task ownership, decision authority, and accountability relate to one another. This includes considering who performs the work, who can shape its direction, and who is expected to answer for its consequences.

These relationships have long been contested within UX. Practitioners enter through diverse disciplinary backgrounds, work across overlapping specializations, and negotiate what distinguishes their contributions from adjacent product and development roles \cite{kouProfessionalizationOnlineCommunity2018}. Their expertise encompasses interpreting user needs, framing problems, evaluating alternatives, and communicating the grounds for decisions, as well as producing design artifacts. Online professional communities provide settings in which practitioners articulate this knowledge, assess advice, and debate the scope and value of their work \cite{kouExploringKnowledgeCreation2018, grayCoproducingCuratingDefining2019}. GenAI enters this existing context of permeable occupational boundaries and uneven organizational influence, creating new occasions to negotiate who should participate in design work and on what terms.

Research on GenAI in design and product teams already identifies changes in collaboration, ownership, and professional competence. Generative tools can increase colleagues' independence in exploring solutions while leaving substantial demands for specialist refinement, integration, and evaluation \cite{chenGenUIStudyExploring2025, liVibeCodingProduct2026}. Practitioners also report uncertainty about the value of their expertise, pressure to adopt AI, and perceived encroachment by adjacent roles \cite{zuluWhatDoesGenerative2026}. Organizational expectations and policies shape how these tools are incorporated into practice \cite{takaffoliGenerativeAIUser2024}. An interpretive synthesis further argues that broader access to artifact production can make the continuing work of judgment less visible, leaving designers responsible for outcomes while reducing their authority over the processes that produce them \cite{parsonsMythsIroniesAIAssisted2026a}. Together, these accounts establish that expanded participation and increased production do not necessarily translate into shared influence or reduced demands on expertise.

Building on this work, we investigate how contributors to r/UXDesign interpret and assess GenAI-related changes in UX occupational roles. We examine the grounds on which those changes are accepted or challenged, including whether proposals remain open to revision, whose knowledge warrants involvement, and whether responsibility is accompanied by opportunities to intervene. Their arguments reveal what contributors regard as being at stake in role crossing and why they disagree about how to respond.

We approach these questions through Abbott's concept of \emph{occupational jurisdiction}, which refers to the socially recognized relationship between an occupation and the work it claims, including authority to define problems and determine how they should be addressed \cite{abbottSystemProfessionsEssay2014}. This perspective directs attention to how expertise becomes an accepted basis for organizing and directing work. It also accommodates arrangements in which responsibilities and authority are shared, divided, or subordinated. We use jurisdiction to examine contributors' claims about artifact production, recognition of expertise, decision authority, and accountability. In doing so, we treat encroachment as a characterization to investigate, rather than presuming that crossing a role boundary is illegitimate or that preserving designers' authority necessarily produces desirable outcomes.

Our empirical setting is r/UXDesign, an occupation-focused online community that describes itself as a place for \textit{``working UX professionals to talk about what they do at their jobs.''}\footnote{\url{https://www.reddit.com/r/UXDesign/}, accessed August 2026.} Unlike broader AI-coding forums (such as r/vibecoding), r/UXDesign centers on UX workplace relationships and professional standing, making it well suited for examining how occupational boundaries are negotiated. These discussions provide access to reported organizational changes and to the arguments contributors make about how design work should be organized. We conducted a hybrid thematic analysis of 138 purposively selected posts and their 5,876 comments, drawn from posts published between mid-February and late August 2026. Our analysis combined jurisdiction-related sensitizing concepts with inductive coding to address two research questions:

\begin{itemize}
    \item \textbf{RQ1.} How do contributors to r/UXDesign interpret changes in UX practitioners' task ownership, decision authority, and accountability associated with generative AI?
    \item \textbf{RQ2.} What strategies do contributors propose, support, and contest for negotiating, defending, or adapting UX occupational roles in response to these changes?
\end{itemize}

This paper contributes an empirical account of how contributors to a UX practitioner community interpret GenAI related role crossing when production, authority and responsibility do not align. Rather than treating a non-designer's ability to generate artifacts as the outcome of role change, we use jurisdiction to ask what that artifact is taken to establish and what room remains to question, redirect, or reject the work. Across the accounts, contributors distinguished between generated work that remained provisional and work treated as settled, between review as a means of exercising design judgment and review as repair, and between role expansion that afforded greater influence and that which only added work. We further examined how contributors proposed and contested response strategies and the tensions within them. We extend prior accounts of GenAI-enabled role crossing by showing how similar forms of participation in artifact production appear alongside different opportunities to influence design decisions and different expectations of responsibility.

\section{Background and Related Work} 
\label{sec:background}

\subsection{UX as an Unsettled Occupation and Online Professional Communities}
\label{sec:ux-profession}

User experience (UX) has become a recognizable area of professional practice, yet its boundaries, knowledge base, and routes of entry remain unsettled \cite{kouProfessionalizationOnlineCommunity2018, clemmensenOrganizedUXProfessionalism2022}. The occupation draws on HCI, design, psychology, computing, and user research, with practitioners entering through diverse educational backgrounds and working across overlapping roles \cite{branchUserExperienceUX2021, rosePreparingFutureUX2020}. This breadth supports multidisciplinary collaboration while complicating efforts to specify what belongs distinctively to UX. Professionalization consequently involves continuing negotiation over what constitutes UX knowledge, who qualifies as a practitioner, and how UX differs from adjacent design and development work \cite{kouProfessionalizationOnlineCommunity2018, kouPracticeLedAccountConceptual2019}.

UX competence involves more than just proficiency with tools or interface production. Accounts of industry expectations consistently connect technical knowledge with communication, adaptability, stakeholder mediation, business awareness, and the ability to justify design decisions \cite{rosePreparingFutureUX2020,winterWhatMakesGood2024, branchUserExperienceUX2021}. These capabilities develop through participation in organizational settings. As newcomers enter practice, their understandings of competence shift toward contextual judgment, communication, and negotiating the value of UX work \cite{grayEvolutionDesignCompetence2014}. Established practitioners likewise rebalance specialization, broader knowledge, and collaboration as technologies and project demands change \cite{steaneTShiftingIdentitiesPractices2020}. Competence therefore involves interpreting situations and selecting appropriate courses of action, including adapting methods to particular users, organizational constraints, and design problems \cite{stoltermanNatureDesignPractice2008c, grayItsMoreMindset2016}. These accounts distinguish the visible outputs of UX work from the wider capabilities involved in producing, evaluating, and advocating for them.

Online communities provide settings in which this heterogeneous occupation develops shared knowledge and standards \cite{kouProfessionalizationOnlineCommunity2018, grayCoproducingCuratingDefining2019}. Through discussions on UX StackExchange, practitioners evaluate methods and collectively articulate what constitutes useful design knowledge, with the discourses of professional experience establishing the credibility of advice \cite{kouExploringKnowledgeCreation2018, kouUnderstandingSocialRoles2018, kouWhatYouRecommend2018}. Research on \mbox{r/userexperience} documents practitioners debating entry routes, credentials, distinctions between UX and UI, and strategies for securing organizational recognition, boundary work through which they articulate what qualified UX professionals know and why their expertise should influence product development \cite{kouProfessionalizationOnlineCommunity2018}. Such claims encounter a persistent organizational tension between maintaining UX as a specialist domain and distributing user-centered capabilities across functions \cite{clemmensenOrganizedUXProfessionalism2022}. Earlier shifts in development methods produced the same tension. Studies of UX in Agile organizations found strong expertise but limited influence \cite{kuusinenAgileUserExperience2012, dasilvaUnderstandingUXDesigner2013}. Securing influence consequently requires rhetorical work, as practitioners use research, credibility, design artifacts, and compromise to make recommendations persuasive \cite{roseArguingDesignTaxonomy2016}. 

Prototypes are not neutral in this work. What a prototype prototypes, and which aspects of a design it filters and manifests, shapes what it can be used to argue \cite{houdeChapter16What1997, limAnatomyPrototypesPrototypes2008}, and Buxton's distinction between sketches that invite exploration and prototypes that describe a settled direction \cite{buxtonSketchingUserExperiences2010} is echoed in findings that fidelity itself serves persuasion \cite{roseArguingDesignTaxonomy2016}. Producing designs and establishing authority over design decisions are thus related but distinct aspects of professional practice.

This literature establishes that ambiguous boundaries, uneven authority, and the need to demonstrate distinctive expertise were features of UX practice before the widespread adoption of generative AI, and that online communities are sites where practitioners collectively interpret these conditions and formulate responses. We examine how contributors to r/UXDesign discuss the relationship between artifact production, professional competence, and decision authority as generative AI enables adjacent roles to participate more directly in design work.

\subsection{Generative AI in Design and Product Work}
\label{sec:genai-design-work}
Generative AI is becoming part of UX work through brainstorming, research planning, summarization, and the production of interfaces and functional prototypes \cite{takaffoliGenerativeAIUser2024,chenGenUIStudyExploring2025,liVibeCodingProduct2026}. Interviews with UX practitioners identified largely individual experimentation and unclear organizational policies, leaving practitioners to judge appropriate use and output quality themselves \cite{takaffoliGenerativeAIUser2024}. This continues an earlier pattern in which AI-enabled design support tools before the current wave mostly operated on interface elements rather than the design thinking practitioners found most valuable, and few were adopted \cite{luBridgingGapUX2022, stigeArtificialIntelligenceAI2024}. Creative practitioners more generally judge new tools by workflow integration and organizational constraint as much as capability \cite{palaniDontWantFeel2022}.

Generative tools also create opportunities for participation across roles. Product managers and engineers can explore and communicate interface ideas with less reliance on UX designers, while encountering difficulties refining initial outputs into designs that meet product requirements \cite{chenGenUIStudyExploring2025}. Accounts of vibe coding similarly describe increased independence in producing functional prototypes alongside continuing dependence on specialist expertise for debugging, integration, and evaluation \cite{liVibeCodingProduct2026}. In the design of GenAI-powered applications, prompts provide a shared representation through which designers, engineers, and product managers shape both user experience and computational behavior \cite{subramonyamPrototypingPromptsEmerging2025}, illustrating how prompting can change the relationship between disciplinary expertise and participation in product decisions.

Expanded participation can also unsettle competence, ownership, and responsibility. Interviews with UX designers found experienced practitioners confident in their originality, creativity, and empathy and treating GenAI as assistive, while identifying skill degradation and job replacement as risks concentrated on junior designers \cite{liUserExperienceDesign2024}. Creative professionals in other fields describe both worries and expectations that prompt reflection on what creativity itself consists of \cite{inieDesigningParticipatoryAI2023}, and game industry professionals characterized text-to-image tools as an ``adapt-or-die'' situation in which adoption was driven by fear of falling behind \cite{vimpariAdaptorDieTypeSituation2023}. Practitioners also report uncertainty about the value of their expertise, pressure to adopt GenAI, and perceived encroachment when colleagues attempt work associated with their roles \cite{zuluWhatDoesGenerative2026}. In product teams, increased autonomy coexists with tensions over shared design outputs, skepticism toward AI-generated contributions, and changing expectations of junior and senior practitioners \cite{liVibeCodingProduct2026}. Ownership may come to be associated with defining goals and directing work rather than producing outputs, while responsibility for evaluating and standing behind those outputs remains human \cite{liVibeCodingProduct2026,zuluWhatDoesGenerative2026}. Product managers surveyed at one large technology company likewise described a blurring of their role with software engineering \cite{ulloaProductManagerPractices2026}, and 65\% of more than 900 designers in an industry survey reported taking on more product or engineering responsibilities \cite{fundAIDesign20262026}.

Taken together, prior work establishes that GenAI can broaden participation, blur role boundaries, and reshape practitioners' understanding of their expertise. What remains less understood is how expanded production capabilities translate into decision authority within particular work arrangements. Such distinctions cannot be understood through production capabilities alone, motivating our use of occupational jurisdiction as an analytical lens.


\subsection{Occupational Jurisdiction and Technological Change}
\label{sec:occupational-jurisdiction}

Occupational jurisdiction concerns the socially recognized relationship between an occupation and the work it claims, including authority to define problems and determine how they should be addressed \cite{abbottSystemProfessionsEssay2014}. Possessing relevant knowledge or performing particular activities does not, by itself, establish jurisdiction: claims over work must gain recognition within the arrangements through which that work is organized \cite{abbottSystemProfessionsEssay2014}. This distinction directs attention beyond whether someone can produce a design artifact to whether their contribution becomes an accepted basis for directing design work. Barley's account of technology as an occasion for structuring, in which the same machine produced different role arrangements in different departments, makes the same point for organizational change more broadly \cite{barleyTechnologyOccasionStructuring1986}. Workplace divisions of labor need not reproduce formal occupational boundaries, and jurisdiction need not involve exclusive control; settlements can distribute responsibilities or establish subordinate and advisory relationships \cite{abbottSystemProfessionsEssay2014}. This allows changes in professional work to be examined without reducing them to either continued autonomy or occupational replacement.

Abbott's account offers several concepts we draw on \cite{abbottSystemProfessionsEssay2014}. Professional work involves diagnosing a problem, inferring a course of action, and prescribing treatment, and a jurisdiction weakens when that reasoning comes to seem routine, because routine work can be delegated or taken over. UX practitioners, who hold no licensure, make their claims chiefly in the workplace. And disputes over work end in settlements that need not be exclusive: one group may be subordinate to another, the work may be divided, a group may keep control of the knowledge that others apply, or it may retain only an advisory say over what others do.

Workplace artifacts participate in these negotiations by representing knowledge, supporting claims to authority, and establishing occupational legitimacy \cite{bechkyObjectLessonsWorkplace2003}. Research on knowledge boundaries similarly distinguishes transferring knowledge across a boundary from translating or transforming it, and argues that approaches suited to transfer fall short when actors' interpretations and interests differ \cite{carlileTransferringTranslatingTransforming2004}. Research on AI-supported planning further shows how detailed representations can obscure the interpretive expertise required to use them, encouraging stakeholders to regard expert mediation as unnecessary \cite{leonardiKnowingEnoughBe2026}, while a synthesis of research on professions argues that expertise is generated, applied, and recognized through interactions rather than held as an individual possession \cite{pakarinenRelationalExpertiseWhat2025}. Together, these studies suggest examining not only who produces artifacts, but how artifacts become grounds for recognizing expertise and allocating authority.

HCI research on other expert domains shows similar negotiations: data scientists welcomed automation of routine modeling while insisting on retaining judgment over problem framing and validation \cite{wangHumanAICollaborationData2019}, and pathologists onboarding an AI assistant wanted to understand its limits before delegating any part of their assessment \cite{caiHelloAIUncovering2019}. Responses to technological change can involve defending some occupational boundaries while opening others: in accounting and law, protecting professional interests has depended on collaboration with technologists who then claim greater influence \cite{faulconbridgeGenerativeMachineLearning2026}, and radiologists interpret AI's jurisdictional implications divergently within one profession \cite{scarbroughAIBeholderIntraProfessional2025}. 

This synthesis guides our two research questions. For \textbf{RQ1}, we distinguish \emph{task ownership} (who performs work), \emph{decision authority} (whose diagnosis and inference carry weight in defining, redirecting, approving, or rejecting it), and \emph{accountability} (who is expected to answer for the outcome). The first two are closely tied to Abbott's account of occupational claims and settlements \cite{abbottSystemProfessionsEssay2014}; accountability is an additional analytic distinction useful when responsibility remains with designers despite reduced influence \cite{parsonsMythsIroniesAIAssisted2026a}. For \textbf{RQ2}, we examine how contributors' proposed strategies enact distinct stances: \emph{defending} an existing claim, \emph{negotiating} a shared or conditional arrangement, or \emph{adapting} the work UX claims.


\section{Method}
\label{sec:method}

\subsection{Research Site}
\label{sec:site}
r/UXDesign is an online community focused on UX practice, where contributors recount workplace experiences and seek others' perspectives on their work. Previous HCI research has used subreddit discussions to examine UX professionalization \cite{kouProfessionalizationOnlineCommunity2018, kouUnderstandingSocialRoles2018}, communication challenges \cite{shuklaCommunicationChallengesReported2024}, and perceptions of AI in design work \cite{shuklaDeskillingCognitiveOffloading2025}.

It is one of the largest communities dedicated to UX, with more than 250,000 members and over 75,000 weekly visitors as of August 2026, and it redirects job-seeking questions and portfolio reviews to weekly threads. This occupational focus provides a setting in which GenAI is discussed in relation to UX roles and working relationships. The threaded format makes contributors’ accounts available alongside responses that may challenge their interpretations or qualify proposed strategies. Examining these exchanges helps us address both research questions by connecting interpretations of role changes with arguments about how to respond.



As participation in r/UXDesign does not establish professional status, we refer to posters and commenters as ``contributors'' and treat descriptions of professional roles and workplace situations as self-reports.

\subsection{Data Collection}
\label{sec:data}
We collected all posts published on r/UXDesign between mid February and late August 2026, which yielded 2080 posts. We narrowed this set in two passes. In the first we filtered posts using a keyword list developed iteratively by the research team, including general terms such as AI and generative AI, terms tied to organizational adoption such as AI in teams, speed, and efficiency, and names of tools and models such as ChatGPT, Claude, and Stitch. This produced roughly 700 AI-related posts. In the second pass we read these posts and retained only those in which contributors described other organizational roles taking up, claiming, or being handed design work, or described changes in task ownership, decision authority, and accountability connected to AI adoption. We excluded posts that stayed within the boundaries of the poster's own tool use, such as prompt tips or tool comparisons. This left a final corpus of 138 posts and their 5,876 comments (comments per thread: $M = 42.58$, $SD = 43.81$, $Mdn = 32$, $IQR = 34.50$) and 9,973 upvotes. Most threads carried workplace-oriented flairs, primarily ``Career growth \& collaboration'' (56 posts, 40.6\%) and ``Tools, apps, plugins, AI'' (51 posts, 37.0\%). Further, posts and comments were written by 1,914 distinct accounts, excluding deleted accounts and moderator bots (distinct accounts per thread: $Mdn = 19$, $M = 25.2$). Participation was dispersed: 57\% of accounts commented only once, and in the median thread the most active account wrote 17\% of the comments.

\subsection{Analysis}
\label{sec:analysis}
We analyzed the corpus using a hybrid thematic approach combining deductive and inductive coding \cite{feredayDemonstratingRigorUsing2006, braunUsingThematicAnalysis2006}. Five researchers participated in the analysis. Familiarization involved reading posts and comments to develop an understanding of the material. We used a lightweight custom tool to annotate excerpts and record analytic memos. The tool saved this material to a shared Google Sheet, making the developing coding available for review across the team. 

The deductive strand drew on the literature on occupational jurisdiction and boundary work \cite{abbottSystemProfessionsEssay2014, gierynBoundaryWorkDemarcationScience1983, nelsonDefiningWhatWe2014}. Initial sensitizing codes covered jurisdictional claims, encroachment by adjacent roles, redistribution and degradation of work, expertise rearticulation, boundary expansion, and negotiated settlement. These concepts provided starting points for examining how contributors linked expertise to claims over work. In relation to RQ1, the analytical focus concerns how contributors interpret the authority and responsibilities accompanying changes in task ownership. RQ2 concerns the arrangements they advocate or challenge in response, including the grounds they offer for accepting or resisting those arrangements.

Alongside these sensitizing concepts, researchers developed additional codes through reading the posts and comments, recording their interpretations in memos. Open coding produced more than 500 distinct codes. We divided the posts among the five researchers in batches within the annotation tool, met regularly to discuss emerging codes and memos, and resolved differences in interpretation through discussion rather than inter-rater reliability \cite{mcdonaldReliabilityInterraterReliability2019}. We grouped related codes into intermediate categories and refined these into the final themes through further team discussion, checking each against its coded excerpts.


We identified threads (posts) as T1--T138 in corpus order. These identifiers refer to each post rather than individual speakers. Because our research questions concern interpretations of role changes and the strategies contributors propose, support, and contest across discussions, rather than individual trajectories, we have not assigned individual speaker identifiers to every contributor. We distinguish original posters (OPs) from commenters to contextualize accounts and responses, clarifying distinct speakers and repeated pseudonyms where these matter to the analysis. Quotations are verbatim apart from bracketed insertions and marked ellipses; where a source was deleted after coding, we quote from our coding record and say so.

\section{Findings}
\label{sec:findings}
Addressing \textbf{RQ1} (Section~\ref{sec:rq1}), contributors described differing relationships between producing design artifacts and directing work. Accounts of constrained review appeared alongside reports of retained approval or easier revision. Contributors also raised concerns about credit and blame, and about recognition for expanded roles. Addressing \textbf{RQ2} (Section~\ref{sec:rq2}), contributors proposed and contested responses that defend, negotiate, or adapt UX's role, including business metrics, machine-readable design rules, relocated design effort, adjacent work, and governance of generated artifacts (Table~\ref{tab:rq2}). Throughout, we contrast accounts within the same threads, because the corpus does not describe a single direction of change.

Two accounts introduce the distinction between producing alternatives and changing an existing design. Contributors in T41 and T30 described colleagues generating interfaces while they were on vacation, but the reported consequences differed. The OP of T41, the only designer at a five-person company, returned from a one-week break to find the interface they had researched, designed, and tested was \textit{``completely different. It's lost its personality and is a copy pasted version from a Claude iteration.''} The OP also noted that most of the structure and flow remained intact. They later reported that their boss apologized and said they valued the foundation but had run into pain points when testing it. T30's OP, a solo designer at a different company, had logged into Slack to discover that the sales team had vibe coded alternative landing pages and a dashboard while they were away, calling it a \textit{``workshop.''} Neither account shows that design expertise had become dispensable. T41's boss reportedly valued it, and T30's OP reported that the product team regarded the sales output as slop. T41 reports changes to an existing interface without the designer's involvement. T30 reports an experiment with alternative designs, without establishing that those alternatives were adopted. The comparison raises a question that runs through the findings: when does colleagues' participation in producing artifacts alter who directs the work?

\subsection{Interpreting Changes in Task Ownership, Decision Authority, and Accountability (RQ1)}
\label{sec:rq1}

\subsubsection{Generated artifacts as claims: credibility and its limits} 
\label{sec:artifacts}
Participants reported generated artifacts arriving from product managers (T116), a CEO telling a developer to \textit{``just put it into Claude and see what it comes up with''} (T65), a sales team (T30), engineering leads (T25), and PMs and QA staff submitting pull requests (T63). The roles differed, and so did the status the artifact acquired. The common risk participants identified was that a high-fidelity generated prototype could function as a claim on decision authority. The OP of T51 described the version that most concerned them:

\begin{quote} 
    \textit{``People are piping Claude directly into our design systems and generating screens using our actual components. It looks legitimate because it's borrowing our visual language. But a design system contains components, not judgment. The AI knows how to use our buttons and cards but it has no idea why they exist or when they shouldn't. And because the output looks like our product, people assume the design process already happened.''} 
\end{quote} 

Here designers' earlier work is what lends the generated screen its credibility, and in these accounts credibility is what connects production to authority. An artifact that looks like the product is taken as evidence that diagnosis and inference have already been done, so producing it operates as a claim on decision authority. A commenter in T51 drew the distinction that runs through many threads: \textit{``Teams doing it well still run the process, just faster and with more options on the table. The ones in trouble confused `we can generate a screen in 30 seconds' with `we did design.'\,''} The artifact, on this reading, is not the problem; the inference drawn from it is. Other accounts described AI-generated feedback replacing conversations in which designers had explained their decisions. The OP of T64 described a product manager who \textit{``just takes the screens from Figma, feeds them to Claude, then sends me the convoluted feedback text file that Claude spits out, and that's that,''} in place of the review meeting where the designer had explained their decisions; a commenter in T23 called the result \textit{``just the product owner and a sycophantic text machine.''} In T60, a commenter observed that \textit{``[i]f you take out the word AI, you could literally tell the same story in 1990 with the CEO using PowerPoint,''} and the OP replied: \textit{``It's just that PowerPoint usually looked like shit and everyone knew it, and now AI does stuff that looks more legit.''} The exchange suggests that, in this contributor’s view, plausible-looking generated output can make bypassing design easier to justify than a visibly rough earlier stand-in.

Other accounts show that contributors could disagree about how much authority to give a generated artifact. A commenter in T51 described their PM's \textit{``poor UI drafts''} wherein the designer \textit{``took it as a specification and a design intention, only to discover after one month of work that he did not actually care about what he had created.''} Here the designer initially treated a draft as a specification even though the PM had not intended it that way. In T24, where the OP anticipated becoming an \textit{``HTML Prototype Polisher II''} (below), a commenter reported months of a similar workflow in which product owners supplied \textit{``the intent of the project, limitations, existing patterns''} through a UX-controlled prototyping system rather than solutions: \textit{``we have as much a voice as we always had [...] So we are actually able to push back more easily because redoing a design is a trivial process.''} The OP of T63, whose title described PMs and QA \textit{``pushing PRs over my head,''} clarified that \textit{``[t]hese are not going to prod without my approval, me and my team are still the gatekeepers on all design changes.''} And T25's OP, who had opened by describing duties \textit{``being stripped away right in front of me,''} clarified that \textit{``[t]his isn't something that has happened yet''} and that developers still \textit{``refer to me for any UX questions.''} These contrasting accounts suggest that authorship alone does not determine the artifact's organizational standing. The accounts differ in whether the artifact is offered as an intention or an effectively settled direction (T25, T51), whether review occurs while significant changes remain feasible (T24), and whether approval or substantial revision is available (T63, T24). We use these distinctions to interpret participants’ claims about influence, rather than treating them as tested predictors of collaboration or encroachment. 

\subsubsection{Speed as justification}
\label{sec:speed}
Where the artifact supplied the occasion, speed supplied the justification. Participants described organizations in which delivery speed had become the primary criterion by which their work was evaluated. The OP of T50 put it this way:

\begin{quote}
    \textit{``Lately it feels like the entire conversation around AI has solely become centered on speed. Shipping faster, building faster, launching faster, etc. It feels like `how quickly can we do this?' has become the primary metric for success. Questions like `hey should we actually build this?' `who's our target user?' or `what's the purpose of this?' seem to have fallen by the wayside.''}
\end{quote}

Because those diagnostic questions are central to UX's claim to decision authority, treating them as skippable under speed pressure can reframe design reasoning as a removable step and redistribute jurisdiction. Contributors also described proposals to reassign design work. The OP of T31 described a newly hired executive who found Figma \textit{``annoying''} and \textit{``sees it as an extra layer between PMs and developers,''} proposing that the process become \textit{``PM -> Dev, with designers mostly qa'ing ai-generated stuff.''} If implemented, this proposal would give product managers greater authority over interface decisions and assign designers to checking the results. A commenter in T128 generalized, \textit{``If you work in tech, this is most orgs these days. It's AI pandemonium and everyone in is fear of losing their job so trying to prove their immediate impact by skipping any sort of framing or validation process, vibing something up, and shipping.''} Contributors offered their own explanations: \textit{``[t]he output of AI is not nearly as good as what humans produce, so AI has to be sold on speed''} (T50). Others questioned whether speed could remain an advantage: the OP of T1 shared that AI use mainly raised the company's expectations of how quickly work should be done, and \textit{``[w]hen everyone can ship fast, shipping fast is no longer a competitive advantage''} (T128). Several insisted the pressure was not new: \textit{``[t]he same (lack of) process has generally applied to design [...], it's just turbocharged now,''} and \textit{``UX never really fit into Agile, for that matter. We don't really fit into AI either''} (both T50). In these accounts the difference is intensity; a chronic friction had become acute.

\subsubsection{Review, repair, and responsibility}
\label{sec:review}

Contributors did not, for the most part, describe design work disappearing. They described it moving later in the process, toward review and repair, and coined titles for the result: \textit{``HTML Prototype Polisher II''} (T24), \textit{``damage control operator''} (T45), and, in T45's title, \textit{``The reviewer of the reviewers of AI slop.''} We distinguish participants who anticipate this shift from those who report it-- a forecast is a claim to peers about where design's role is heading, whereas a report describes an arrangement in a particular workplace, and treating one as the other would overstate how far work has changed. T24's OP described a rollout underway for about a month and anticipated less room for decision-making: \textit{``So far, it feels like my new role here is to perfect this prototype (using AI)... I feel like I'll have even less room for debating and decision making now, and that my role is becoming `HTML Prototype Polisher II'.''} Others reported reassignment as settled. A commenter in T30 wrote: \textit{``My PM told me last week, they will do the designing with claude now and my job in the age of AI is to improve claude skills and review their prototypes `cause its more efficient'.''} The OP of T45, formerly the UX and product lead for roughly twenty developers, described a trial in which \textit{``every software engineer comes up with their own features, `does research' (asking an LLM what to build), and then builds it,''} leaving them \textit{``reviewing large terribly designed features built by AI and because I can't push back on the whole thing since it's built-built, asking to fix only the easy heuristic stuff.''} A product lead in T42 described \textit{``polishing turds generated by the founder''} as \textit{``much more janitorial than anything else,''} and a commenter in T117 described a review step that engineers were \textit{``opting to skip... at times for things they consider `small'.''}

These accounts identify the conditions under which late involvement becomes a problem, such as review after implementation, many contributors generating changes in parallel, and objection limited to surface fixes. This is close to what Abbott calls an advisory position \cite{abbottSystemProfessionsEssay2014}. Unlike the shift from production to evaluation reported for individual GenAI users \cite{leeImpactGenerativeAI2025}, the output evaluated here is other people's. Contributors also discussed who received credit or blame for AI-assisted work. These concerns intersected with constrained review, but the accounts describe different relationships between responsibility and control. A commenter in T47 reported blame around their own AI-assisted work, stating, \textit{``If AI makes a mistake (e.g. removing a small field), I'm blamed for it. If the design turns out well, it's `oh what a great job AI did.' Basically you can't take credit for any successes and you will get blamed for any failures.''} A commenter in T39 offered a generalized warning about developers' vibe-coded features:

\begin{quote}
    \textit{There is no penalty for bad design when devs vibe code their way through a feature, because code never has to pass design reviews. [\ldots] but the design team is on the hook if you don't reject it in time. But you can't reject it if you don't work in the dev environment all the time. Even if you were able to reject it, you get fired for not worshipping Velocity.}
\end{quote}

T47's commenter reports receiving blame for errors in their own AI-assisted work. T39's commenter warns that designers could be held responsible for failing to reject developers' work while also being penalized for slowing delivery; the comment does not describe a specific instance of such a penalty. T45's OP reports being unable to challenge already-built features as a whole, but does not specify who would be held answerable for their consequences. These accounts distinguish limited opportunities to intervene from reported or anticipated blame. 

Participants also questioned whether reassignment saved the time it was meant to. A commenter in T46 offered a test rather than a measurement, saying that \textit{``if checking the output takes longer than doing it properly, the tool is not saving you time yet. For UX, that happens a lot.''} A commenter in T34 called reconstructing missing requirements \textit{``the hidden tax: AI compresses the first draft, but reconstructing the requirements just moves the work upstream,''} and a commenter in T31 (deleted; quoted from our coding record) argued that \textit{``[t]raining it on all that context is a full-time design job in itself.''} These are arguments about where work goes, not measured comparisons; the corpus shows participants reasoning that time saved upstream is repaid downstream by whoever reviews.

\subsubsection{Role expansion and its recognition}
\label{sec:expansion}
Participants described roles merging and expanding in several directions, and their accounts differ on which direction and whether the expansion was recognized. A commenter in T112 stated it as one-way: \textit{``PMs are developing design skills while designers aren't developing PM skills. Quality is still a lot to be desired but really only design cares about that.''} Others reported designers expanding into implementation and coordination, and what varied was recognition. A commenter in T31 was \textit{``asked recently to `act like a project manager - you're now a project manager for your AI and responsible for it' and when I asked if I'd get PM salary to go with the PM risk there was silence in response.''} By contrast, a commenter in T117 described senior designers who \textit{``already take on additional PM tasks (with a handsome promotion, ofc) and write JIRA tickets so that the team wouldn't have to rely on bad AI-pilled PMs.''} A commenter in T116 who had moved from Figma to building an iOS app in code found it \textit{``insane how my role has shifted and how much more I can focus on the product, not chasing pixels,''} and a commenter in T66 whose working prototype had displaced Figma as the developers' source of truth wrote: \textit{``I've never had more influence over product decisions once people actually try my ideas in action.''} The asymmetry is not that crossing runs in one direction; it is that the same expansion can arrive as a promotion, an unpaid addition to an existing role, or a reorganization imposed from above. Performing adjacent tasks did not by itself settle who held recognized responsibility for them.

Formal restructuring also appeared. The OP of T58 reported an announced merger of front-end, back-end, and QA into \textit{``AI Engineer''} and of PM and design into \textit{``Product Generalist'':} \textit{``There won't be a `designer' anywhere on the org chart anymore.''} A commenter replied: \textit{``We are also being asked to design, develop, and maintain quality. How the hell would that happen? When its three matured professions?''} A further contradiction surfaced between expectations and resources. The OP of T59, encouraged to go all-in on AI, reported that a pricing change put the team on a \textit{``fairly severe diet of tokens''}: \textit{``[e]ven after optimizing my prompting and choosing a very lightweight model, I still burned through 20\% of my monthly token budget in just two hours.''} In T44, one commenter described a company-wide AI mandate followed by restriction to cheaper models. These accounts establish a reported contradiction between mandated speed and rationed means; they do not establish what the mandates were for.

Table~\ref{tab:arrangements} compares four accounts of work on generated artifacts. The T24 contributors describe similar workflows but differ in the influence they expect or report. In T63, the UX team retains approval while struggling to coordinate changes; in T45, the contributor reports being unable to reject already-built features. These accounts distinguish assigned review work from opportunities to redirect decisions. They do not establish that any arrangement is typical or that one workflow necessarily develops into another.

\begin{table*}[t]
\caption{Contrasting accounts of producing and reviewing
generated work. The two T24 rows represent different
contributors.}
\label{tab:arrangements}
\centering
\small
\setlength{\tabcolsep}{5pt}
\renewcommand{\arraystretch}{1.12}

\begin{tabularx}{\textwidth}{
    @{}
    P{0.12\textwidth}
    P{0.24\textwidth}
    P{0.24\textwidth}
    Y
    @{}
}
\toprule
Account &
Work produced by adjacent roles &
UX work described &
Scope for influencing decisions \\
\midrule
T24, original poster & Product owners bring HTML prototypes to initial project meetings after defining projects separately. & During a rollout underway for about a month, the contributor expects to refine prototypes for handoff to developers. & The contributor fears less room for debate and decision-making. \\
\addlinespace
T24, commenter & Product owners prototype intent and constraints using a UX-controlled design system. & Designers apply research findings and revise the prototypes. & The contributor reports retained influence and easier pushback, attributing this to inexpensive revision and developers' capacity to implement alternatives. \\
\addlinespace
T63, original poster & PMs and QA staff submit increasingly substantial changes as pull requests. & The UX team reviews larger changes and seeks a process for coordinating overlapping work. & UX approval is required before production. The contributor welcomes small fixes but reports duplicated effort and concern about the direction of larger changes. \\
\addlinespace
T45, original poster & Engineers select features and build them with AI in a trial workflow. & The UX/product lead reviews work from roughly twenty engineers. & The contributor reports being unable to reject already-built features as a whole and requesting only easy corrections. \\
\bottomrule
\end{tabularx}

\par\smallskip
\begin{minipage}{\textwidth}
\footnotesize
\textit{Note.} All entries summarize self-reports.
\end{minipage}
\end{table*}

\subsection{Strategies: proposed, contested, and reported (RQ2)}
\label{sec:rq2}
Contributors proposed, debated, and sometimes reported enacting responses to redistribution: making design judgment legible to leadership or AI systems, relocating intervention, expanding into adjacent work, and governing generated artifacts. We distinguish advice, counterarguments, and reported action where possible, interpreting their jurisdictional claims. Table~\ref{tab:rq2} summarizes these interpretations without claiming exhaustiveness.

\begin{table*}[t]
\caption{Recurring responses in the corpus, interpreted
through occupational jurisdiction. Stances mark how a
proposed response relates to the claim over UX work
(defend, negotiate, or adapt); they are not verified
outcomes or an exhaustive taxonomy.}
\label{tab:rq2}
\centering
\small
\setlength{\tabcolsep}{5pt}
\renewcommand{\arraystretch}{1.12}

\begin{tabularx}{\textwidth}{
    @{}
    P{0.20\textwidth}
    P{0.23\textwidth}
    P{0.24\textwidth}
    Y
    @{}
}
\toprule
Response theme &
Change addressed / stance &
Claim about design work &
Limitation or disagreement \\
\midrule
Business-facing evidence (\S\ref{sec:legbiz}) & Speed used to question design's value; \emph{defend} & Design judgment contributes to outcomes beyond throughput & Designers may not set success metrics (T68) \\
\addlinespace
Machine-readable design rules (\S\ref{sec:legmachine}) & Generated output appears legitimate; \emph{negotiate/adapt} & Design shapes rules used in production & Others may use those rules without designers (T111, T117) \\
\addlinespace
Relocating intervention (\S\ref{sec:relocate}) & Late review and repair; \emph{adapt} & Design frames problems or evaluates outcomes & Authority to intervene may predate GenAI (T6) \\
\addlinespace
Implementation/product work (\S\ref{sec:claiming}) & Changing task boundaries; \emph{adapt} & Design may also claim building or product activities & Access, reward, and preference vary (T93, T97, T108) \\
\addlinespace
Governing generated artifacts (\S\ref{sec:governing}) & Premature closure and limited review; \emph{defend/negotiate} & Review should permit substantial challenge or rejection & A rule may lack enforcement (T63, T65) \\
\bottomrule
\end{tabularx}
\end{table*}

\subsubsection{Making judgment legible to the business}
\label{sec:legbiz}
One response to speed as the criterion of value (Section~\ref{sec:rq1}) was to defend design's claim in leadership's own terms. A commenter in T31, a designer of ten years running their own studio, argued that \textit{``respect at the leadership table is earned in their currency,''} advising dropping design jargon, letting data inform decisions, and treating the work as \textit{``a job, not a passion project.''} Suggestions included tracking adoption, retention, task completion, and churn (T22, T68), and learning \textit{``how to move organisations by speaking to business risk, cost and uncertainty around any company stated goal or aim''} (T25). A commenter in T6 supplied the rationale, stating that \textit{``when you're never wrong in a measurable way, you're also never right in a measurable way.''} Some reported running comparisons. A commenter in T34 described a PM who \textit{``pushed for designs to be prototyped in Figma Make without any research beforehand''} and \textit{``was essentially arguing that our jobs weren't needed'':}

\begin{quote}
\textit{``So we actually tested it with him. We created two prototypes: one based solely on his product brief and prompts and another based on research we gathered (competitors, user needs, features, etc.) before prototyping. We ran usability tests on both to see which performed better with users and without a shock to us, the version backed by research received much better feedback.''}
\end{quote}

Replies identified the condition on which this strategy depends. In T68, where a head of product was generating structure, copy, and hierarchy directly from prompts, a commenter argued that the company's success metrics were probably \textit{``on time, bug free,''} which \textit{``empowers their PM to act like this and bypass UX''}: \textit{``Set the metrics to be customer outcomes, and UX will be brought back into the conversation. If the company won't set customer-centric success metrics, than OP is not going to be able to practice UX Design.''} Another commenter asked how this would help \textit{``if the head of product is incompetent... unless a directive comes directly from a higher up.''} The original adviser then acknowledged that the OP would need an organizational champion. The exchange qualifies the advice by making its implementation depend on senior support; it does not establish agreement about the value of metrics or demonstrate their effectiveness.

\subsubsection{Making judgment legible to the machine} 
\label{sec:legmachine}
Another response was to shape generated output by making design knowledge usable by AI tools. Contributors codified this knowledge through design.md files, Claude configuration and skill files, and MCP connections to design systems. We interpret these efforts in relation to Abbott's intellectual jurisdiction \cite{abbottSystemProfessionsEssay2014}, asking whether shaping the rules used in production also affords influence over what is built. A commenter in T34 stated that the rationale for doing so was to \textit{``make the design rules explicit and agent-readable instead of asking the model to guess the system from vibes.''} The OP of T12 reported the most developed version, after agents had reinvented existing components and hard-coded values that already had tokens:

\begin{quote}
\textit{``So we invested in AI-readability and made it an actual requirement, same tier as accessibility. Not `the docs mention AI' but `an agent with no context can build an on-system screen from our components without a human correcting it.'... We started testing the system like a product. We run a set of standard prompts, `build a settings page,' `build a data table with filters,' against the system and score how on-system the output is. When it fails, that's a docs bug or a naming bug, and it gets fixed like one.''}
\end{quote}

Contributors disagreed about whether introducing these tools would preserve their influence. A commenter in T136 advocated taking the initiative, arguing that \textit{``[t]he bigger risk isn't sharing it. It's someone else introducing it without the UX team shaping how it's used. If you introduce it, you control the narrative''}. For others it looked like packaging their own judgment for use without them. The OP of T111, a solo designer whose team was exploring a workflow in which engineers would drop a ticket in Slack and receive a mockup for later review, wrote that \textit{``it feels like I'm being asked to systematize a core part of my judgment and role,''} against \textit{``the reality that if I'm not training a model to do this they can probably hire someone who will.''} This example is an anticipated threat in an exploratory arrangement, not a reported ultimatum, where the OP also noted a recent raise and a general inclination to embrace AI. The OP of T117 reported a consequence in an arrangement already in place where two weeks after making their design system \textit{``LLM friendly''}, work they were \textit{``very proud of''}, their product managers \textit{``got word of that workflow and started using it to generate their own designs, sometimes bypassing the entire design validation phase.''} The finding presents a conflicting report wherein the system was deemed useful by the designer but was also sometimes used to bypass the designer. Even AI supporters described limits, where the OP of T116 found that Claude ignored the design system it was given, producing output that felt \textit{``like working after a junior who randomly places frames on the screen without any logic,''} and a commenter in T34 cautioned that \textit{``[a] design.md file isn't a design system.''} T12 describes designers specifying and testing how agents use a design system; T117 describes product managers using such resources while sometimes bypassing validation. These accounts distinguish shaping the resources used to generate designs from participating in decisions about what is built. They do not establish that codification necessarily preserves or diminishes designers' authority.

\subsubsection{Relocating the seat}
\label{sec:relocate}
Responding to late review and repair, other contributors proposed relocating design effort away from producing polished artifacts in the middle of the workflow, toward either end. Upstream meant problem framing, discovery, and constraint setting. A commenter in T25 told the OP that \textit{``as AI compresses the execution layer (where it sounds like you currently sit), the move is to shift your focus upward. Let them have their AI-generated feature mocks.''} A highly upvoted comment in T51 proposed a rule: \textit{``no AI-generated UI until the problem, user context, constraints, and decision criteria are written down. Otherwise it's just component-shaped guessing.''} One commenter in T6 described upstream standing as something achieved before AI, and the sequence matters:

\begin{quote}
\textit{``I've spent the last 5 years leading an enterprise UX team, and we are thriving. It's been a long haul effort by the team around relationship building, process improvements, and delivering designs with `white glove' service, including full documentation of all specs and research... Now as we move into the era of AI... we are treating it as an opportunity to deliver higher quality, feature rich design mocks. And we aren't gatekeeping; we are encouraging PMs, devs, strategy (even\ldots sales) to experiment with the tools. More often than not it leads to those people realizing they aren't designers, however they are much more effective at communicating their ideas.''}
\end{quote}

Here welcoming others' experiments and maintaining a claim to specialist expertise coexist; the upstream position preceded AI, and the observation that colleagues discover they are not designers is the lead's own evaluation. Downstream meant validation, instrumentation, and improving live code. The OP of T49 proposed to \textit{``[r]eact to real code, rather than plan pre-code,''} since \textit{``no one is going to wait for UX to flesh out user journeys and wireframes before building.''} A reply reframed rather than endorsed this: \textit{``I would not frame it as UI first and UX later. The thing to protect is decision quality, not the old deliverable sequence,''} which \textit{``usually means fewer polished artifacts and more leverage points: design system rules, prompt patterns, release checklists, instrumentation.''}

\subsubsection{Claiming implementation and product work}
\label{sec:claiming}
A related response to role expansion (Section~\ref{sec:expansion}) was a counter-claim: if adjacent roles could claim design work, designers could claim adjacent work by getting repository access, setting up a local environment, and shipping pull requests, \textit{``the fastest and funnest way to stay relevant today imho''} (T49). A commenter in T23 reported having done so: \textit{``I saw the writing on the wall a year ago at my company and started teaching myself how to use codex. Now I'm connected to my teams GitHub and I can pull branches and implement my own designs and send PRs to my eng partners to review.''} A commenter in T84 reported \textit{``shipping our entire front end via a couple of [...] agents I work with through slack,''} adding that \textit{``[i]t's been trial and error, but I can reliably vibe code a PR that can pass review from our developers,''} and that their biggest problem was now setting boundaries around which bugs they would address. Others argued for claiming product management: a commenter in T116 hoped \textit{``that designers are going to be the one to become PMs,''} because \textit{``so many PMs are delusionally pro-AI and lack both taste and empathy for users.''} 

Across threads, contributors raised objections concerning access, compensation, and the work they wanted to do. Permission: a commenter in T93, at a firm that had asked designers to touch the codebase, reported that \textit{``engineers are blocking anything backend [...] All our PR's have been denied/ignored by engineering; basically a colossal waste of time all to make the CEO happy.''} Reward: a commenter in T108 argued that designers \textit{``shipping code''} were doing front-end work \textit{``which was a skillset being undervalued to begin with''} and that \textit{``[b]y going along with it, you're consenting to being undervalued.''} Preference: in T97, a commenter who had chosen UX for \textit{``the problem solving, research, strategy etc of a design''} wrote that \textit{``this is not the job I signed up to do,''} and asked developers, \textit{``do YOU even want to design?''} An exchange in T39 distinguished learning to code from gaining access to development decisions. To \textit{``Design is shifting. Shift with it,''} a reply objected that \textit{``you can't turn designers into devs overnight [...] Imagine me trying to `integrate myself' into their code base with my vibe coded slop. Ain't happening,''} and the first commenter clarified: \textit{``I don't mean go learn to code and be in their code. But be in their process.''} A further respondent, using the same pseudonym as T45's OP, challenged whether this advice was feasible. They argued that inclusion depended on the company establishing a process and questioned whether one designer could keep up with 10--20 developers. They also described being a software engineer themselves, yet being asked to teach twenty developers product design. The exchange therefore remained unresolved over whether individual adaptation could overcome organizational exclusion and the volume of work requiring review.

\subsubsection{Governing generated artifacts}
\label{sec:governing}
A final set of responses addressed artifacts treated as settled and review that arrives late, seeking to govern generated artifacts by attaching requirements to their use. One approach was interrogation: \textit{``ask them how they got to their solution, if they say AI, you've already won''} (T94). A commenter in T25 generalized that people who make their own mockups \textit{``cannot articulate the why behind a design, because AI did all the thinking for them,''} though a reply cautioned that the same people would use Claude to answer the critique. An account in T25 shows what scrutiny looked like in practice:

\begin{quote}
\textit{``A business analyst vibe coded a solution, reasoning it helped them understand a complex regulated process and what software could do for it. I was brought in after their research concluded. In one workshop, we audited the value of every feature in the vibe coded app. A small amount of scrutiny trimmed a lot of AI slop that fell apart under questioning. We identified the real use cases, ran more workshops to validate workflows and business requirements, then vibe coded the actual solution.''}
\end{quote}

The contributor reports using the prototype to examine features and revise the solution through further workshops. In this account, scrutiny changed what was built while generation remained part of the workflow. A second approach fixed the artifact's status before review: \textit{``treat it as a sketch. I'll come back with the final product later''} (T28). A commenter in T51 proposed labeling AI-to-Figma output \textit{``synthetic first pass''} and requiring \textit{``three notes before anyone reviews the screen: the user/job, the assumption it tests, and the part of the design system it borrowed. If someone can't fill those in, the artifact goes to the parking lot,''} a protocol that \textit{``keeps non-design folks in the room.''} A third approach was institutional. A commenter in T65 reported proposing, at partner level, \textit{``a design gate where we ensure vibe coded designs are reviewed by design before they are pushed to production,''} assessing it as \textit{``So far it's worked, not ideal.''} In T63, a commenter recommended a RACI chart, since PMs pushing through their own decisions predated AI and should be solved \textit{``the same way it's always been solved. Process, methodology, responsibility, governance''}; a reply qualified that \textit{``a RACI doc/agreement is only as good as the governance that enforces it. They're often ignored.''} A commenter in T23 made the accountability argument directly: \textit{``If they want to be responsible for it they should be held accountable for negative outcomes like we would.''} These accounts distinguish proposing a formal review requirement from securing colleagues' compliance with it. Not everyone endorsed governing the artifact: a commenter in T39 saw no option \textit{``other than letting them tokenmaxx their horrible product out into the world, where they will get no traction,''} and several participants described disengaging from a project (T41) or leaving the field (T58, T113).

\section{Discussion}
\label{sec:discussion}
Our findings highlight that contributors to r/UXDesign debated more than who can generate a design artifact. They described situations in which colleagues’ generated proposals remained open to design input and others in which decisions appeared largely settled before design review. We interpret these contrasts through occupational jurisdiction \cite{abbottSystemProfessionsEssay2014}. Drawing on work on knowledge boundaries and relational expertise, we examine how production relates to decision authority and what contributors' responses imply for occupational recognition. We then consider implications for AI-supported tools and workflows.

\subsection{Production and Decision Authority}
\label{sec:disc-authority}
The contrasting accounts in Section~\ref{sec:rq1} show why access to artifact production is an insufficient basis for interpreting changes in design authority. In T24, the OP describes product owners arriving with solutions developed in isolation and worries that design work is becoming prototype polishing. A different participant reports several months of a broadly similar workflow, but distinguishes its organization: product owners articulate intent and constraints, prototypes draw on a UX-controlled design system, and designers incorporate research and redirect solutions. This commenter attributes easier pushback to inexpensive revision and developers' increased capacity to implement alternatives. The comparison suggests that working on another person's generated artifact can involve substantially different opportunities to shape the work.

These differences do not form two cleanly separated arrangements. In T63, the OP initially describes growing review demands, overlapping changes, and concerns about colleagues bypassing design. In a reply, they clarify that their team still approves every design change before it reaches production. Approval therefore coexists with coordination problems and concern about control over the direction of work. T45 presents a different constraint, where the OP reports reviewing already-built features and being able to request only easy corrections. Read together, these accounts distinguish authority to approve a change from opportunities to influence its premises, coordinate it with other work, and secure substantial revision. 

Read through Abbott's account, these contrasts suggest different jurisdictional settlements \cite{abbottSystemProfessionsEssay2014}: in some accounts designers and product owners share a division of labor (T24, T25); in others designers keep approval but strain to exercise it (T63); in others they are left with an advisory or subordinate role over work directed elsewhere (T45, and as proposed in T31). Research on GenAI in design has shown that adjacent roles can now produce design artifacts, and that practitioners experience this as blurred boundaries \cite{chenGenUIStudyExploring2025, liVibeCodingProduct2026, zuluWhatDoesGenerative2026}. Our accounts show why that description needs further specification. Similar crossings of tasks appear alongside different distributions of decision authority and review responsibilities.

Arguments that broader access to production can leave designers responsible for outcomes while reducing their authority over the process have recently been made \cite{parsonsMythsIroniesAIAssisted2026a}. Our accounts specify how this tension appears and how it is qualified: review can become restricted to corrections, retained approval can coexist with mounting coordination demands, and inexpensive revision can support greater influence.

The distinction between approving a change and influencing its premises draws on Bechky's account of how workplace artifacts organize relations among occupations \cite{bechkyObjectLessonsWorkplace2003}. Prior HCI research establishes that an artifact's apparent completeness is consequential: fidelity serves persuasion \cite{roseArguingDesignTaxonomy2016}, and detailed AI representations can obscure the interpretive expertise needed to evaluate them \cite{leonardiKnowingEnoughBe2026}. In Carlile's terms, such an artifact is handled as if knowledge could simply be transferred across the design boundary, when differences in interpretation and interest call for translation and negotiation \cite{carlileTransferringTranslatingTransforming2004}. This clarifies what is and is not new. Contributors themselves traced the wish to bypass design and speed pressure to PowerPoint (T60) and Agile (T50), and prior work documents limited UX influence well before GenAI \cite{kuusinenAgileUserExperience2012, roseArguingDesignTaxonomy2016}. In T45, the contributor links limited scope for objection to features already being built; in T51, the OP describes colleagues treating screens that resemble the product as evidence that design work has already occurred. These accounts suggest how generated artifacts can narrow deliberation. The contrasting practices in T24 and T25 indicate that this consequence depends on how teams use the artifacts.



\subsection{Securing Recognition and Review}
\label{sec:disc-legibility}

AI-readable design rules can shape generated output without settling who evaluates it. T12's OP describes rewriting design-system guidance for agents and testing their output, while also reporting benefits for human users of the documentation. T117's OP likewise takes pride in an LLM-friendly design system but reports product managers sometimes bypassing validation. The tension concerns the relationship between shaping resources that others use and retaining a role in evaluating what they produce. T12 does not report a loss of authority, and T117 does not establish that such loss inevitably follows codification.

Outcome metrics raise a different problem. In T68, a commenter recommended customer-outcome metrics as a way to bring UX back into decisions. A respondent questioned whether this would help without a directive from senior leadership; the original adviser then acknowledged the need for an organizational champion. T65's reported design gate and T63's exchange about enforcement similarly concern whether colleagues will act on a proposed review process. These exchanges are consistent with Pakarinen and Huising's account of expertise as constituted through interactions \cite{pakarinenRelationalExpertiseWhat2025}. They direct attention to the organizational support needed to put a proposal into practice, rather than treating articulation of expertise as sufficient to secure authority.

Elish's moral crumple zone concerns responsibility attributed to people with limited control over an automated system \cite{elishMoralCrumpleZones2019}. The accounts in Section~\ref{sec:rq1} raise this concern without establishing the same relationship. T47's commenter reports blame for errors in their own AI-assisted work, whereas T39's commenter offers a generalized warning about being held responsible for failing to reject developers' work. T45 reports constrained review without specifying who would be held answerable for poor outcomes. These distinctions matter because assigned review work, capacity to intervene, and attribution of blame need not coincide. Establishing a moral-crumple-zone relationship would require tracing how blame is assigned after an adverse outcome alongside the reviewer's actual control.

\subsection{Role Expansion and Occupational Recognition}
\label{sec:disc-expansion}

Contributors described expansion into adjacent work as both a route to greater influence and an additional demand from employers (Sections~\ref{sec:expansion} and~\ref{sec:claiming}). A commenter in T66 linked greater influence to a working prototype that colleagues used, whereas T108's OP questioned compensation for newly required implementation work. A commenter in T117 reported promotion alongside additional PM duties. These accounts support distinguishing expanded tasks from the influence and recognition they bring; they do not establish that expansion protects employment. The disagreement in T97 also complicates a craft-versus-judgment interpretation. One commenter resisted coding because they had chosen UX for problem solving and research, while commenters in T66 and T116 welcomed building as a way to focus on the product. The disputes concern whether crossing is permitted (T93), what control it confers (T24, T63), whether it is rewarded (T31, T108, T117), and whether the practitioner wants it (T97).

Huising shows how retaining routine work can give professionals access to clients and relationships through which they exercise authority \cite{huisingHiveHoldProducing2015}. This provides a reason to examine the influence that implementation work affords, although our accounts do not establish the same relational mechanism. Nelson and Irwin show how engagement with a new technology can reshape occupational identity \cite{nelsonDefiningWhatWe2014}. Our findings identify contested terms of that engagement in UX. They suggest that advice to expand a role needs to address which decisions the practitioner can influence and whether the additional work is recognized, rather than treating expansion itself as evidence of successful adaptation.

\subsection{Implications for HCI Research and Design Practice}
\label{sec:implications}
The distinctions contributors drew between provisional and settled artifacts, and between approval and practical influence (Sections~\ref{sec:artifacts} and~\ref{sec:review}), suggest considerations for tools and workflows, which we offer as hypotheses rather than tested recommendations. Contributors proposed treating live output as a sketch (T28) and labeling generated screens as preliminary while recording their rationale (T51). Tools could support these practices by distinguishing a proposal's status from a recorded approval decision. T63 also shows the limits of introducing version control alone. The team already used pull requests and retained approval, yet contributors independently built overlapping changes. Tools could therefore help colleagues see what work others are proposing before implementation begins, alongside supporting comparison and review of completed changes. Creative practitioners already use version histories as a palette of alternatives that gives them confidence to explore \cite{stermanCreativeVersionControl2022}; branching could likewise preserve generated alternatives for comparison. Studies of code review find that understanding a change is the central task of reviewing, and that review also builds team awareness and surfaces alternative solutions \cite{bacchelliExpectationsOutcomesChallenges2013}. Design review of generated changes could be supported in the same way, with tools that show what changed and why, and with workflows that set whether review precedes implementation, whether the reviewer can return the work as a whole, and how many parallel changes one reviewer absorbs. 

HCI studies could follow generated proposals through workplace decisions to examine whether reviewers can challenge the problem definition or secure substantial revision, the opportunities that separated the two T24 accounts (Table~\ref{tab:arrangements}). Such evaluations could distinguish recorded approval from practical influence and examine the review workload these arrangements create. The relevant outcome is whether the process supports informed collective decisions, without assuming that reserving approval for designers necessarily improves them.

\section{Limitations and Future Work}
\label{sec:limitations}
We purposively selected discussions of occupational role change, including accounts of beneficial arrangements as well as concerns. This selection may overrepresent contributors experiencing or anticipating disruption, so our findings characterize how these changes are debated rather than their prevalence within UX practice. All workplace accounts are self-reports by pseudonymous contributors whose roles, seniority, and organizations we cannot verify, and reports that a strategy was enacted or worked are reports, not observations. Arguments expressed in these discussions may reflect aspirations or secondhand understandings as well as workplace experience; we therefore do not treat every contribution as an independent practitioner account. The forum's interactional record shows how the community responded to claims, not what happened afterward in the poster's organization. The account counts in Section~\ref{sec:data} describe pseudonymous usernames rather than verified individuals and are reported descriptively; our analysis did not trace individual contributors across threads, noting repeated pseudonyms only where they affected our claims, and no claim depends on counts of people.

Contributors' organizations differ in size, sector, geographic location, and design maturity—factors that likely matter for jurisdiction—but organizational context is known only where a contributor stated it. We cannot systematically compare organizational settings or establish how differences between them account for the contrasting experiences. This also limits our ability to specify where the findings may transfer. We claim analytic rather than statistical generalization \cite{gubaEpistemologicalMethodologicalBases1982}. Our findings also do not address how design expertise develops when execution is cheaply generated. Technology can disrupt routes to competence by removing routine learning tasks \cite{beaneShadowLearningBuilding2019}; whether this holds for UX requires direct study of novice practitioners.


\section{Conclusion}
\label{sec:conclusion}
The accounts examined here show why broader participation in producing design artifacts does not establish who can direct the work. Reading r/UXDesign through the lens of occupational jurisdiction, we found contributors describing generated artifacts that were treated as settled and generated artifacts that were treated as sketches; speed adopted as the primary criterion of value and speed questioned as a durable advantage; review work restricted to corrections and arrangements with retained approval or reported influence through inexpensive revision. What separated these accounts was not whether adjacent colleagues participated in design work but which rights, obligations, and practical capacities accompanied their participation. Similar workflows thus correspond to arrangements in which design's jurisdiction is retained, shared, reduced to advice, or subordinated. The responses contributors proposed and contested address different aspects of these arrangements. Codifying design knowledge can shape the resources others use, while outcome metrics and review rules seek support for influencing decisions. Expansion into implementation or product work can involve reported gains in influence as well as disputed expectations and rewards. For HCI, these findings motivate evaluating AI-supported workflows through the opportunities reviewers have to challenge a proposal's premises and secure substantial revision, alongside the workload required to exercise that influence. UX has renegotiated its boundaries before; the present renegotiation is, on this evidence, still open.


\bibliographystyle{ACM-Reference-Format}
\bibliography{references, sample-base}

@inproceedings{rosePreparingFutureUX2020,
	address = {New York, NY, USA},
	series = {{SIGDOC} '20},
	title = {Preparing {Future} {UX} {Professionals}: {Human} {Skills}, {Technical} {Skills}, and {Dispositions}},
	isbn = {978-1-4503-7525-2},
	shorttitle = {Preparing {Future} {UX} {Professionals}},
	url = {https://dl.acm.org/doi/10.1145/3380851.3416774},
	doi = {10.1145/3380851.3416774},
	language = {en},
	urldate = {2023-10-26},
	booktitle = {Proceedings of the 38th {ACM} {International} {Conference} on {Design} of {Communication}},
	publisher = {Association for Computing Machinery},
	author = {Rose, Emma J. and Putnam, Cynthia and MacDonald, Craig M.},
	month = oct,
	year = {2020},
	pages = {1--8},
}

@inproceedings{parsonsMythsIroniesAIAssisted2026a,
	address = {New York, NY, USA},
	title = {Myths and {Ironies} of {AI}-{Assisted} {Design}},
	isbn = {979-8-4007-2563-0},
	url = {https://dl.acm.org/doi/10.1145/3800645.3813086},
	doi = {10.1145/3800645.3813086},
	language = {en},
	urldate = {2026-09-22},
	booktitle = {Proceedings of the 2026 {Designing} {Interactive} {Systems} {Conference}},
	publisher = {Association for Computing Machinery},
	author = {Parsons, Paul C},
	month = jun,
	year = {2026},
	pages = {523--535},
}

@inproceedings{luBridgingGapUX2022,
	address = {New York, NY, USA},
	title = {Bridging the {Gap} {Between} {UX} {Practitioners}’ {Work} {Practices} and {AI}-{Enabled} {Design} {Support} {Tools}},
	isbn = {978-1-4503-9156-6},
	url = {https://dl.acm.org/doi/10.1145/3491101.3519809},
	doi = {10.1145/3491101.3519809},
	language = {en},
	urldate = {2025-05-30},
	booktitle = {{CHI} {Conference} on {Human} {Factors} in {Computing} {Systems} {Extended} {Abstracts}},
	publisher = {Association for Computing Machinery},
	author = {Lu, Yuwen and Zhang, Chengzhi and Zhang, Iris and Li, Toby Jia-Jun},
	month = apr,
	year = {2022},
	pages = {1--7},
}

@inproceedings{kouPracticeLedAccountConceptual2019,
	address = {New York, NY, USA},
	title = {A {Practice}-{Led} {Account} of the {Conceptual} {Evolution} of {UX} {Knowledge}},
	isbn = {978-1-4503-5970-2},
	url = {https://dl.acm.org/doi/10.1145/3290605.3300279},
	doi = {10.1145/3290605.3300279},
	language = {en},
	urldate = {2023-09-13},
	booktitle = {Proceedings of the 2019 {CHI} {Conference} on {Human} {Factors} in {Computing} {Systems}},
	publisher = {Association for Computing Machinery},
	author = {Kou, Yubo and Gray, Colin M.},
	month = may,
	year = {2019},
	pages = {1--13},
}

@inproceedings{grayItsMoreMindset2016,
	address = {New York, NY, USA},
	title = {"{It}'s {More} of a {Mindset} {Than} a {Method}": {UX} {Practitioners}' {Conception} of {Design} {Methods}},
	isbn = {978-1-4503-3362-7},
	shorttitle = {"{It}'s {More} of a {Mindset} {Than} a {Method}"},
	url = {https://dl.acm.org/doi/10.1145/2858036.2858410},
	doi = {10.1145/2858036.2858410},
	language = {en},
	urldate = {2023-09-13},
	booktitle = {Proceedings of the 2016 {CHI} {Conference} on {Human} {Factors} in {Computing} {Systems}},
	publisher = {Association for Computing Machinery},
	author = {Gray, Colin M.},
	month = may,
	year = {2016},
	pages = {4044--4055},
}

@inproceedings{grayEvolutionDesignCompetence2014,
	address = {New York, NY, USA},
	title = {Evolution of design competence in {UX} practice},
	isbn = {978-1-4503-2473-1},
	url = {https://dl.acm.org/doi/10.1145/2556288.2557264},
	doi = {10.1145/2556288.2557264},
	language = {en},
	urldate = {2024-01-25},
	booktitle = {Proceedings of the {SIGCHI} {Conference} on {Human} {Factors} in {Computing} {Systems}},
	publisher = {Association for Computing Machinery},
	author = {Gray, Colin M.},
	month = apr,
	year = {2014},
	pages = {1645--1654},
}

@inproceedings{palaniDontWantFeel2022,
	address = {New York, NY, USA},
	series = {{CHI} '22},
	title = {“{I} don’t want to feel like {I}’m working in a 1960s factory”: {The} {Practitioner} {Perspective} on {Creativity} {Support} {Tool} {Adoption}},
	isbn = {978-1-4503-9157-3},
	shorttitle = {”{I} don’t want to feel like {I}’m working in a 1960s factory”},
	url = {https://dl.acm.org/doi/10.1145/3491102.3501933},
	doi = {10.1145/3491102.3501933},
	urldate = {2026-09-10},
	booktitle = {Proceedings of the 2022 {CHI} {Conference} on {Human} {Factors} in {Computing} {Systems}},
	publisher = {Association for Computing Machinery},
	author = {Palani, Srishti and Ledo, David and Fitzmaurice, George and Anderson, Fraser},
	month = apr,
	year = {2022},
	pages = {1--18},
}

@misc{fundAIDesign20262026,
	type = {Substack newsletter},
	title = {{AI} in {Design} 2026: {The} inflection point is here},
	shorttitle = {{AI} in {Design} 2026},
	url = {https://designerfund.substack.com/p/ai-in-design-2026-the-inflection},
	urldate = {2026-11-26},
	journal = {Designer Fund},
	author = {{Designer Fund}},
	month = may,
	year = {2026},
}

@article{branchUserExperienceUX2021,
	title = {Do {User} {Experience} ({UX}) {Design} {Courses} {Meet} {Industry}’s {Needs}? {Analysing} {UX} {Degrees} and {Job} {Adverts}},
	volume = {24},
	issn = {1460-6925},
	shorttitle = {Do {User} {Experience} ({UX}) {Design} {Courses} {Meet} {Industry}’s {Needs}?},
	url = {https://doi.org/10.1080/14606925.2021.1930935},
	doi = {10.1080/14606925.2021.1930935},
	number = {4},
	urldate = {2024-08-23},
	journal = {The Design Journal},
	publisher = {Routledge},
	author = {Branch, James and Parker, Christopher J. and Evans, Mark},
	month = jul,
	year = {2021},
	pages = {631--652},
}

@inproceedings{bacchelliExpectationsOutcomesChallenges2013,
	title = {Expectations, outcomes, and challenges of modern code review},
	issn = {1558-1225},
	url = {https://ieeexplore.ieee.org/abstract/document/6606617},
	doi = {10.1109/ICSE.2013.6606617},
	urldate = {2026-11-27},
	booktitle = {2013 35th {International} {Conference} on {Software} {Engineering} ({ICSE})},
	publisher = {IEEE},
	author = {Bacchelli, Alberto and Bird, Christian},
	month = may,
	year = {2013},
	pages = {712--721},
}

@book{buxtonSketchingUserExperiences2010,
	title = {Sketching {User} {Experiences}: {Getting} the {Design} {Right} and the {Right} {Design}},
	isbn = {978-0-08-055290-3},
	shorttitle = {Sketching {User} {Experiences}},
	language = {en},
	publisher = {Morgan Kaufmann},
	author = {Buxton, Bill},
	month = jul,
	year = {2010},
}

@book{abbottSystemProfessionsEssay2014,
	title = {The {System} of {Professions}: {An} {Essay} on the {Division} of {Expert} {Labor}},
	isbn = {978-0-226-18966-6},
	shorttitle = {The {System} of {Professions}},
	language = {en},
	publisher = {University of Chicago Press},
	author = {Abbott, Andrew},
	month = feb,
	year = {2014},
}

@article{vimpariAdaptorDieTypeSituation2023,
	title = {“{An} {Adapt}-or-{Die} {Type} of {Situation}”: {Perception}, {Adoption}, and {Use} of {Text}-to-{Image}-{Generation} {AI} by {Game} {Industry} {Professionals}},
	volume = {7},
	shorttitle = {“{An} {Adapt}-or-{Die} {Type} of {Situation}”},
	url = {https://dl.acm.org/doi/10.1145/3611025},
	doi = {10.1145/3611025},
	number = {CHI PLAY},
	urldate = {2026-08-30},
	journal = {Proceedings of the ACM on Human-Computer Interaction},
	author = {Vimpari, Veera and Kultima, Annakaisa and Hämäläinen, Perttu and Guckelsberger, Christian},
	month = nov,
	year = {2023},
	pages = {Article 379, 34 pages},
}

@article{steaneTShiftingIdentitiesPractices2020,
	title = {T-{Shifting} {Identities} and {Practices}: {Interaction} {Designers} in the {Fourth} {Industrial} {Age}.},
	volume = {14},
	issn = {1991-3761},
	shorttitle = {T-{Shifting} {Identities} and {Practices}},
	url = {https://ijdesign.org/index.php/IJDesign/article/view/3728},
	language = {en},
	number = {3},
	urldate = {2026-09-06},
	journal = {International Journal of Design},
	author = {Steane, Jamie and Briggs, Jo and Yee, Joyce},
	month = dec,
	year = {2020},
	pages = {85--96},
}

@inproceedings{shuklaDeskillingCognitiveOffloading2025,
	address = {New York, NY, USA},
	series = {{CHI} {EA} '25},
	title = {De-skilling, {Cognitive} {Offloading}, and {Misplaced} {Responsibilities}: {Potential} {Ironies} of {AI}-{Assisted} {Design}},
	isbn = {979-8-4007-1395-8},
	shorttitle = {De-skilling, {Cognitive} {Offloading}, and {Misplaced} {Responsibilities}},
	url = {https://dl.acm.org/doi/10.1145/3706599.3719931},
	doi = {10.1145/3706599.3719931},
	urldate = {2025-05-12},
	booktitle = {Proceedings of the {Extended} {Abstracts} of the {CHI} {Conference} on {Human} {Factors} in {Computing} {Systems}},
	publisher = {Association for Computing Machinery},
	author = {Shukla, Prakash and Bui, Phuong and Levy, Sean S and Kowalski, Max and Baigelenov, Ali and Parsons, Paul},
	month = apr,
	year = {2025},
	pages = {1--7},
}

@article{mcdonaldReliabilityInterraterReliability2019,
	title = {Reliability and {Inter}-rater {Reliability} in {Qualitative} {Research}: {Norms} and {Guidelines} for {CSCW} and {HCI} {Practice}},
	volume = {3},
	doi = {10.1145/3359174},
	language = {en},
	number = {CSCW},
	journal = {Proceedings of the ACM on Human-Computer Interaction},
	author = {McDonald, Nora and Schoenebeck, Sarita and Forte, Andrea},
	month = nov,
	year = {2019},
	pages = {23},
}

@inproceedings{liUserExperienceDesign2024,
	address = {Honolulu HI USA},
	title = {User {Experience} {Design} {Professionals}’ {Perceptions} of {Generative} {Artificial} {Intelligence}},
	isbn = {979-8-4007-0330-0},
	url = {https://dl.acm.org/doi/10.1145/3613904.3642114},
	doi = {10.1145/3613904.3642114},
	language = {en},
	urldate = {2025-03-04},
	booktitle = {Proceedings of the {CHI} {Conference} on {Human} {Factors} in {Computing} {Systems}},
	publisher = {ACM},
	author = {Li, Jie and Cao, Hancheng and Lin, Laura and Hou, Youyang and Zhu, Ruihao and El Ali, Abdallah},
	month = may,
	year = {2024},
	pages = {1--18},
}

@inproceedings{inieDesigningParticipatoryAI2023,
	address = {Hamburg Germany},
	title = {Designing {Participatory} {AI}: {Creative} {Professionals}’ {Worries} and {Expectations} about {Generative} {AI}},
	isbn = {978-1-4503-9422-2},
	shorttitle = {Designing {Participatory} {AI}},
	url = {https://dl.acm.org/doi/10.1145/3544549.3585657},
	doi = {10.1145/3544549.3585657},
	language = {en},
	urldate = {2024-04-05},
	booktitle = {Extended {Abstracts} of the 2023 {CHI} {Conference} on {Human} {Factors} in {Computing} {Systems}},
	publisher = {ACM},
	author = {Inie, Nanna and Falk, Jeanette and Tanimoto, Steve},
	month = apr,
	year = {2023},
	pages = {1--8},
}

@article{elishMoralCrumpleZones2019,
	address = {Rochester, NY},
	title = {Moral {Crumple} {Zones}: {Cautionary} {Tales} in {Human}-{Robot} {Interaction}},
	volume = {5},
	shorttitle = {Moral {Crumple} {Zones}},
	url = {https://estsjournal.org/index.php/ests/article/view/260},
	doi = {10.17351/ests2019.260},
	language = {en},
	urldate = {2026-09-07},
	publisher = {Engaging Science, Technology, and Society},
	author = {Elish, Madeleine Clare},
	year = {2019},
	pages = {40--60},
}

@incollection{houdeChapter16What1997,
	address = {Amsterdam},
	title = {Chapter 16 - {What} do {Prototypes} {Prototype}?},
	isbn = {978-0-444-81862-1},
	url = {https://www.sciencedirect.com/science/article/pii/B9780444818621500820},
	doi = {10.1016/B978-044481862-1.50082-0},
	urldate = {2026-09-10},
	booktitle = {Handbook of {Human}-{Computer} {Interaction} ({Second} {Edition})},
	publisher = {North-Holland},
	author = {Houde, Stephanie and Hill, Charles},
	editor = {Helander, Martin G. and Landauer, Thomas K. and Prabhu, Prasad V.},
	month = jan,
	year = {1997},
	pages = {367--381},
}

@incollection{dasilvaUnderstandingUXDesigner2013,
	address = {Berlin, Heidelberg},
	series = {Lecture {Notes} in {Computer} {Science}},
	title = {Understanding the {UX} {Designer}’s {Role} within {Agile} {Teams}},
	volume = {8012},
	isbn = {978-3-642-39228-3 978-3-642-39229-0},
	url = {http://link.springer.com/10.1007/978-3-642-39229-0_64},
	doi = {10.1007/978-3-642-39229-0_64},
	language = {en},
	urldate = {2023-10-29},
	booktitle = {Design, {User} {Experience}, and {Usability}. {Design} {Philosophy}, {Methods}, and {Tools}},
	publisher = {Springer Berlin Heidelberg},
	author = {Da Silva, Tiago Silva and Silveira, Milene Selbach and De O. Melo, Claudia and Parzianello, Luiz Claudio},
	editor = {Marcus, Aaron},
	year = {2013},
	pages = {599--609},
}

@inproceedings{chenGenUIStudyExploring2025,
	address = {New York, NY, USA},
	series = {{DIS} '25},
	title = {The {GenUI} {Study}: {Exploring} the {Design} of {Generative} {UI} {Tools} to {Support} {UX} {Practitioners} and {Beyond}},
	isbn = {979-8-4007-1485-6},
	shorttitle = {The {GenUI} {Study}},
	url = {https://dl.acm.org/doi/10.1145/3715336.3735780},
	doi = {10.1145/3715336.3735780},
	urldate = {2026-09-06},
	booktitle = {Proceedings of the 2025 {ACM} {Designing} {Interactive} {Systems} {Conference}},
	publisher = {Association for Computing Machinery},
	author = {Chen, Xiang ‘Anthony’ and Knearem, Tiffany and Li, Yang},
	month = jul,
	year = {2025},
	pages = {1179--1196},
}

@article{gubaEpistemologicalMethodologicalBases1982,
	title = {Epistemological and methodological bases of naturalistic inquiry},
	volume = {30},
	issn = {1556-6501},
	url = {https://doi.org/10.1007/BF02765185},
	doi = {10.1007/BF02765185},
	language = {en},
	number = {4},
	urldate = {2026-12-01},
	journal = {ECTJ},
	author = {Guba, Egon G. and Lincoln, Yvonna S.},
	month = dec,
	year = {1982},
	pages = {233--252},
}

@article{pakarinenRelationalExpertiseWhat2025,
	title = {Relational {Expertise}: {What} {Machines} {Can}'t {Know}},
	volume = {62},
	issn = {1467-6486},
	shorttitle = {Relational {Expertise}},
	url = {https://onlinelibrary.wiley.com/doi/10.1111/joms.12915},
	doi = {10.1111/joms.12915},
	language = {en},
	number = {5},
	urldate = {2026-12-01},
	journal = {Journal of Management Studies},
	publisher = {John Wiley \& Sons, Ltd},
	author = {Pakarinen, Pauli and Huising, Ruthanne},
	month = jul,
	year = {2025},
	pages = {2053--2082},
}

@article{carlileTransferringTranslatingTransforming2004,
	title = {Transferring, {Translating}, and {Transforming}: {An} {Integrative} {Framework} for {Managing} {Knowledge} {Across} {Boundaries}},
	volume = {15},
	issn = {1047-7039},
	shorttitle = {Transferring, {Translating}, and {Transforming}},
	url = {https://pubsonline.informs.org/doi/abs/10.1287/orsc.1040.0094},
	doi = {10.1287/orsc.1040.0094},
	number = {5},
	urldate = {2026-12-01},
	journal = {Organization Science},
	publisher = {INFORMS},
	author = {Carlile, Paul R.},
	month = oct,
	year = {2004},
	pages = {555--568},
}

@article{beaneShadowLearningBuilding2019,
	title = {Shadow {Learning}: {Building} {Robotic} {Surgical} {Skill} {When} {Approved} {Means} {Fail}},
	volume = {64},
	issn = {0001-8392},
	shorttitle = {Shadow {Learning}},
	url = {https://doi.org/10.1177/0001839217751692},
	doi = {10.1177/0001839217751692},
	language = {EN},
	number = {1},
	urldate = {2026-12-01},
	journal = {Administrative Science Quarterly},
	publisher = {SAGE Publications Inc},
	author = {Beane, Matthew},
	month = mar,
	year = {2019},
	pages = {87--123},
}

@article{huisingHiveHoldProducing2015,
	title = {To {Hive} or to {Hold}? {Producing} {Professional} {Authority} through {Scut} {Work}},
	volume = {60},
	issn = {0001-8392},
	shorttitle = {To {Hive} or to {Hold}?},
	url = {https://doi.org/10.1177/0001839214560743},
	doi = {10.1177/0001839214560743},
	language = {EN},
	number = {2},
	urldate = {2026-11-29},
	journal = {Administrative Science Quarterly},
	publisher = {SAGE Publications Inc},
	author = {Huising, Ruthanne},
	month = jun,
	year = {2015},
	pages = {263--299},
}

@article{stermanCreativeVersionControl2022,
	title = {Towards {Creative} {Version} {Control}},
	volume = {6},
	url = {https://dl.acm.org/doi/10.1145/3555756},
	doi = {10.1145/3555756},
	number = {CSCW2},
	urldate = {2026-11-27},
	journal = {Proceedings of the ACM on Human-Computer Interaction},
	author = {Sterman, Sarah and Nicholas, Molly Jane and Paulos, Eric},
	month = nov,
	year = {2022},
	pages = {336:1--336:25},
}

@inproceedings{leeImpactGenerativeAI2025,
	address = {New York, NY, USA},
	series = {{CHI} '25},
	title = {The {Impact} of {Generative} {AI} on {Critical} {Thinking}: {Self}-{Reported} {Reductions} in {Cognitive} {Effort} and {Confidence} {Effects} {From} a {Survey} of {Knowledge} {Workers}},
	isbn = {979-8-4007-1394-1},
	shorttitle = {The {Impact} of {Generative} {AI} on {Critical} {Thinking}},
	url = {https://dl.acm.org/doi/10.1145/3706598.3713778},
	doi = {10.1145/3706598.3713778},
	urldate = {2026-11-26},
	booktitle = {Proceedings of the 2025 {CHI} {Conference} on {Human} {Factors} in {Computing} {Systems}},
	publisher = {Association for Computing Machinery},
	author = {Lee, Hao-Ping (Hank) and Sarkar, Advait and Tankelevitch, Lev and Drosos, Ian and Rintel, Sean and Banks, Richard and Wilson, Nicholas},
	month = apr,
	year = {2025},
	pages = {1--22},
}

@inproceedings{ulloaProductManagerPractices2026,
	address = {New York, NY, USA},
	series = {{ICSE}-{SEIP} '26},
	title = {Product {Manager} {Practices} for {Delegating} {Work} to {Generative} {AI}: “{Accountability} must not be delegated to non-human actors”},
	isbn = {979-8-4007-2426-8},
	shorttitle = {Product {Manager} {Practices} for {Delegating} {Work} to {Generative} {AI}},
	url = {https://dl.acm.org/doi/10.1145/3786583.3786849},
	doi = {10.1145/3786583.3786849},
	urldate = {2026-11-26},
	booktitle = {Proceedings of the {IEEE}/{ACM} 48th {International} {Conference} on {Software} {Engineering}: {Software} {Engineering} in {Practice}},
	publisher = {Association for Computing Machinery},
	author = {Ulloa, Mara and Butler, Jenna L. and Haniyur, Sankeerti and Miller, Courtney and Amos, Barrett and Sarkar, Advait and Storey, Margaret-Anne},
	month = jul,
	year = {2026},
	pages = {10--21},
}

@article{braunUsingThematicAnalysis2006,
	title = {Using thematic analysis in psychology},
	volume = {3},
	issn = {1478-0887, 1478-0895},
	url = {http://www.tandfonline.com/doi/abs/10.1191/1478088706qp063oa},
	doi = {10.1191/1478088706qp063oa},
	language = {en},
	number = {2},
	urldate = {2022-10-03},
	journal = {Qualitative Research in Psychology},
	author = {Braun, Virginia and Clarke, Victoria},
	month = jan,
	year = {2006},
	pages = {77--101},
}

@article{stigeArtificialIntelligenceAI2024,
	title = {Artificial intelligence ({AI}) for user experience ({UX}) design: a systematic literature review and future research agenda},
	volume = {37},
	copyright = {https://www.emerald.com/insight/site-policies},
	issn = {0959-3845},
	shorttitle = {Artificial intelligence ({AI}) for user experience ({UX}) design},
	url = {https://www.emerald.com/insight/content/doi/10.1108/ITP-07-2022-0519/full/html},
	doi = {10.1108/ITP-07-2022-0519},
	language = {en},
	number = {6},
	urldate = {2025-03-04},
	journal = {Information Technology \& People},
	author = {Stige, Åsne and Zamani, Efpraxia D. and Mikalef, Patrick and Zhu, Yuzhen},
	month = sep,
	year = {2024},
	pages = {2324--2352},
}

@article{kouUnderstandingSocialRoles2018,
	title = {Understanding {Social} {Roles} in an {Online} {Community} of {Volatile} {Practice}: {A} {Study} of {User} {Experience} {Practitioners} on {Reddit}},
	volume = {1},
	issn = {2469-7818, 2469-7826},
	shorttitle = {Understanding {Social} {Roles} in an {Online} {Community} of {Volatile} {Practice}},
	url = {https://dl.acm.org/doi/10.1145/3283827},
	doi = {10.1145/3283827},
	language = {en},
	number = {4},
	urldate = {2024-01-26},
	journal = {ACM Transactions on Social Computing},
	author = {Kou, Yubo and Gray, Colin M. and Toombs, Austin L. and Adams, Robin S.},
	month = dec,
	year = {2018},
	pages = {17:1--17:22},
}

@article{nelsonDefiningWhatWe2014,
	title = {“{Defining} {What} {We} {Do}—{All} {Over} {Again}”: {Occupational} {Identity}, {Technological} {Change}, and the {Librarian}/{Internet}-{Search} {Relationship}},
	volume = {57},
	issn = {0001-4273},
	shorttitle = {“{Defining} {What} {We} {Do}—{All} {Over} {Again}”},
	url = {https://journals.aom.org/doi/abs/10.5465/amj.2012.0201},
	doi = {10.5465/amj.2012.0201},
	language = {en},
	number = {3},
	urldate = {2026-08-30},
	journal = {Academy of Management Journal},
	publisher = {Academy of Management},
	author = {Nelson, Andrew J. and Irwin, Jennifer},
	month = jun,
	year = {2014},
	pages = {892--928},
}

@article{caiHelloAIUncovering2019,
	title = {"{Hello} {AI}": {Uncovering} the {Onboarding} {Needs} of {Medical} {Practitioners} for {Human}-{AI} {Collaborative} {Decision}-{Making}},
	volume = {3},
	shorttitle = {"{Hello} {AI}"},
	url = {https://dl.acm.org/doi/10.1145/3359206},
	doi = {10.1145/3359206},
	number = {CSCW},
	urldate = {2026-09-10},
	journal = {Proceedings of the ACM on Human-Computer Interaction},
	author = {Cai, Carrie J. and Winter, Samantha and Steiner, David and Wilcox, Lauren and Terry, Michael},
	month = nov,
	year = {2019},
	pages = {104:1--104:24},
}

@article{wangHumanAICollaborationData2019,
	title = {Human-{AI} {Collaboration} in {Data} {Science}: {Exploring} {Data} {Scientists}' {Perceptions} of {Automated} {AI}},
	volume = {3},
	shorttitle = {Human-{AI} {Collaboration} in {Data} {Science}},
	url = {https://dl.acm.org/doi/10.1145/3359313},
	doi = {10.1145/3359313},
	number = {CSCW},
	urldate = {2026-09-10},
	journal = {Proceedings of the ACM on Human-Computer Interaction},
	author = {Wang, Dakuo and Weisz, Justin D. and Muller, Michael and Ram, Parikshit and Geyer, Werner and Dugan, Casey and Tausczik, Yla and Samulowitz, Horst and Gray, Alexander},
	month = nov,
	year = {2019},
	pages = {211:1--211:24},
}

@article{limAnatomyPrototypesPrototypes2008,
	title = {The anatomy of prototypes: {Prototypes} as filters, prototypes as manifestations of design ideas},
	volume = {15},
	issn = {1073-0516},
	shorttitle = {The anatomy of prototypes},
	url = {https://dl.acm.org/doi/10.1145/1375761.1375762},
	doi = {10.1145/1375761.1375762},
	number = {2},
	urldate = {2026-09-10},
	journal = {ACM Transactions on Computer-Human Interaction (TOCHI)},
	author = {Lim, Youn-Kyung and Stolterman, Erik and Tenenberg, Josh},
	month = jul,
	year = {2008},
	pages = {7:1--7:27},
}

@inproceedings{kuusinenAgileUserExperience2012,
	address = {Berlin, Heidelberg},
	title = {Agile {User} {Experience} {Development} in a {Large} {Software} {Organization}: {Good} {Expertise} but {Limited} {Impact}},
	isbn = {978-3-642-34347-6},
	shorttitle = {Agile {User} {Experience} {Development} in a {Large} {Software} {Organization}},
	doi = {10.1007/978-3-642-34347-6_6},
	language = {en},
	booktitle = {Human-{Centered} {Software} {Engineering}},
	publisher = {Springer},
	author = {Kuusinen, Kati and Mikkonen, Tommi and Pakarinen, Santtu},
	editor = {Winckler, Marco and Forbrig, Peter and Bernhaupt, Regina},
	year = {2012},
	pages = {94--111},
}

@article{leonardiKnowingEnoughBe2026,
	title = {Knowing {Enough} to {Be} {Dangerous}: {The} {Problem} of “{Artificial} {Certainty}” for {Expert} {Authority} {When} {Using} {AI} for {Decision} {Making} and {Planning}},
	volume = {37},
	issn = {1047-7039},
	shorttitle = {Knowing {Enough} to {Be} {Dangerous}},
	url = {https://pubsonline.informs.org/doi/full/10.1287/orsc.2023.18224},
	doi = {10.1287/orsc.2023.18224},
	number = {2},
	urldate = {2026-09-07},
	journal = {Organization Science},
	publisher = {INFORMS},
	author = {Leonardi, Paul M. and Leavell, Virginia},
	month = mar,
	year = {2026},
	pages = {516--543},
}

@article{faulconbridgeGenerativeMachineLearning2026,
	title = {Generative machine learning in professional work and professional service firms: a research agenda},
	volume = {13},
	issn = {2051-8811},
	shorttitle = {Generative machine learning in professional work and professional service firms},
	url = {https://doi.org/10.1093/jpo/joaf018},
	doi = {10.1093/jpo/joaf018},
	number = {2},
	urldate = {2026-09-07},
	journal = {Journal of Professions and Organization},
	author = {Faulconbridge, James and Elmholdt, Kasper T and Pemer, Frida and Seepma, Aline and Skjølsvik, Tale and Molyneux, Cara},
	month = jun,
	year = {2026},
	pages = {joaf018},
}

@article{zuluWhatDoesGenerative2026,
	title = {What does generative {AI} mean for my professional competence? {Insights} into the perspectives of digital creative professionals},
	issn = {1873-7951},
	shorttitle = {What does generative {AI} mean for my professional competence?},
	url = {https://doi.org/10.1093/iwc/iwaf056},
	doi = {10.1093/iwc/iwaf056},
	urldate = {2026-09-07},
	journal = {Interacting with Computers},
	author = {Zulu, Naomi Chikumbi and Åkesson, Maria and Thomsen, Michel},
	month = mar,
	year = {2026},
	pages = {iwaf056},
}

@inproceedings{roseArguingDesignTaxonomy2016,
	address = {New York, NY, USA},
	series = {{SIGDOC} '16},
	title = {Arguing about design: {A} taxonomy of rhetorical strategies deployed by user experience practitioners},
	isbn = {978-1-4503-4495-1},
	shorttitle = {Arguing about design},
	url = {https://dl.acm.org/doi/10.1145/2987592.2987608},
	doi = {10.1145/2987592.2987608},
	urldate = {2026-09-06},
	booktitle = {Proceedings of the 34th {ACM} {International} {Conference} on the {Design} of {Communication}},
	publisher = {Association for Computing Machinery},
	author = {Rose, Emma and Tenenberg, Josh},
	month = sep,
	year = {2016},
	pages = {1--10},
}

@inproceedings{winterWhatMakesGood2024,
	address = {New York, NY, USA},
	series = {{MuC} '24},
	title = {What {Makes} for a {Good} {UX} {Professional}?: {Development} of a {UX} {Professional} {Competence} {Model}},
	isbn = {979-8-4007-0998-2},
	shorttitle = {What {Makes} for a {Good} {UX} {Professional}?},
	url = {https://dl.acm.org/doi/10.1145/3670653.3670656},
	doi = {10.1145/3670653.3670656},
	urldate = {2026-09-06},
	booktitle = {Proceedings of {Mensch} und {Computer} 2024},
	publisher = {Association for Computing Machinery},
	author = {Winter, Dominique and Stevens, Gunnar},
	month = sep,
	year = {2024},
	pages = {184--195},
}

@inproceedings{clemmensenOrganizedUXProfessionalism2022,
	address = {Cham},
	title = {“{Organized} {UX} {Professionalism}” – {An} {Empirical} {Study} and {Conceptual} {Tool} for {Scrutinizing} {UX} {Work} of the {Future}},
	isbn = {978-3-031-02904-2},
	doi = {10.1007/978-3-031-02904-2_2},
	language = {en},
	booktitle = {Human {Work} {Interaction} {Design}. {Artificial} {Intelligence} and {Designing} for a {Positive} {Work} {Experience} in a {Low} {Desire} {Society}},
	publisher = {Springer International Publishing},
	author = {Clemmensen, Torkil and Iivari, Netta and Rajanen, Dorina and Sivaji, Ashok},
	editor = {Bhutkar, Ganesh and Barricelli, Barbara R. and Xiangang, Qin and Clemmensen, Torkil and Gonçalves, Frederica and Abdelnour-Nocera, José and Lopes, Arminda and Lyu, Fei and Zhou, Ronggang and Hou, Wenjun},
	year = {2022},
	pages = {34--65},
}

@article{barleyTechnologyOccasionStructuring1986,
	title = {Technology as an {Occasion} for {Structuring}: {Evidence} from {Observations} of {CT} {Scanners} and the {Social} {Order} of {Radiology} {Departments}},
	volume = {31},
	issn = {0001-8392},
	shorttitle = {Technology as an {Occasion} for {Structuring}},
	url = {https://www.jstor.org/stable/2392767},
	doi = {10.2307/2392767},
	number = {1},
	urldate = {2026-08-31},
	journal = {Administrative Science Quarterly},
	publisher = {[Sage Publications, Inc., Johnson Graduate School of Management, Cornell University]},
	author = {Barley, Stephen R.},
	year = {1986},
	pages = {78--108},
}

@article{gierynBoundaryWorkDemarcationScience1983,
	title = {Boundary-{Work} and the {Demarcation} of {Science} from {Non}-{Science}: {Strains} and {Interests} in {Professional} {Ideologies} of {Scientists}},
	volume = {48},
	issn = {0003-1224},
	shorttitle = {Boundary-{Work} and the {Demarcation} of {Science} from {Non}-{Science}},
	url = {https://www.jstor.org/stable/2095325},
	doi = {10.2307/2095325},
	number = {6},
	urldate = {2026-08-30},
	journal = {American Sociological Review},
	publisher = {[American Sociological Association, Sage Publications, Inc.]},
	author = {Gieryn, Thomas F.},
	year = {1983},
	pages = {781--795},
}

@article{kouWhatYouRecommend2018,
	title = {"{What} do you recommend a complete beginner like me to practice?": {Professional} {Self}-{Disclosure} in an {Online} {Community}},
	volume = {2},
	shorttitle = {"{What} do you recommend a complete beginner like me to practice?},
	url = {https://dl.acm.org/doi/10.1145/3274363},
	doi = {10.1145/3274363},
	number = {CSCW},
	urldate = {2026-08-30},
	journal = {Proceedings of the ACM on Human-Computer Interaction},
	author = {Kou, Yubo and Gray, Colin M.},
	month = nov,
	year = {2018},
	pages = {94:1--94:24},
}

@inproceedings{kouExploringKnowledgeCreation2018,
	address = {New York, NY, USA},
	series = {{DIS} '18 {Companion}},
	title = {Exploring the {Knowledge} {Creation} {Practices} of {UX} {Designers} on {Stack} {Exchange}},
	isbn = {978-1-4503-5631-2},
	url = {https://dl.acm.org/doi/10.1145/3197391.3205414},
	doi = {10.1145/3197391.3205414},
	urldate = {2026-08-29},
	booktitle = {Proceedings of the 2018 {ACM} {Conference} {Companion} {Publication} on {Designing} {Interactive} {Systems}},
	publisher = {Association for Computing Machinery},
	author = {Kou, Yubo and Gray, Colin M.},
	month = may,
	year = {2018},
	pages = {69--74},
}

@inproceedings{kouProfessionalizationOnlineCommunity2018,
	address = {New York, NY, USA},
	series = {{GROUP} '18},
	title = {Towards {Professionalization} in an {Online} {Community} of {Emerging} {Occupation}: {Discourses} among {UX} {Practitioners}},
	isbn = {978-1-4503-5562-9},
	shorttitle = {Towards {Professionalization} in an {Online} {Community} of {Emerging} {Occupation}},
	url = {https://dl.acm.org/doi/10.1145/3148330.3148352},
	doi = {10.1145/3148330.3148352},
	urldate = {2026-08-29},
	booktitle = {Proceedings of the 2018 {ACM} {International} {Conference} on {Supporting} {Group} {Work}},
	publisher = {Association for Computing Machinery},
	author = {Kou, Yubo and Gray, Colin M.},
	month = jan,
	year = {2018},
	pages = {322--334},
}

@article{bechkyObjectLessonsWorkplace2003,
	title = {Object {Lessons}: {Workplace} {Artifacts} as {Representations} of {Occupational} {Jurisdiction}},
	volume = {109},
	issn = {0002-9602, 1537-5390},
	shorttitle = {Object {Lessons}},
	url = {https://www.journals.uchicago.edu/doi/10.1086/379527},
	doi = {10.1086/379527},
	language = {en},
	number = {3},
	urldate = {2026-08-29},
	journal = {American Journal of Sociology},
	author = {Bechky, Beth A.},
	month = nov,
	year = {2003},
	pages = {720--752},
}

@article{scarbroughAIBeholderIntraProfessional2025,
	title = {The {AI} of the {Beholder}: {Intra}-{Professional} {Sensemaking} of an {Epistemic} {Technology}},
	volume = {62},
	copyright = {© 2024 The Authors. Journal of Management Studies published by Society for the Advancement of Management Studies and John Wiley \& Sons Ltd.},
	issn = {1467-6486},
	shorttitle = {The {AI} of the {Beholder}},
	url = {https://onlinelibrary.wiley.com/doi/abs/10.1111/joms.13065},
	doi = {10.1111/joms.13065},
	language = {en},
	number = {5},
	urldate = {2026-08-29},
	journal = {Journal of Management Studies},
	author = {Scarbrough, Harry and Chen, Yaru and Patriotta, Gerardo},
	year = {2025},
	pages = {1885--1913},
}

@inproceedings{subramonyamPrototypingPromptsEmerging2025,
	address = {New York, NY, USA},
	series = {{CHI} '25},
	title = {Prototyping with {Prompts}: {Emerging} {Approaches} and {Challenges} in {Generative} {AI} {Design} for {Collaborative} {Software} {Teams}},
	isbn = {979-8-4007-1394-1},
	shorttitle = {Prototyping with {Prompts}},
	url = {https://dl.acm.org/doi/10.1145/3706598.3713166},
	doi = {10.1145/3706598.3713166},
	urldate = {2026-08-29},
	booktitle = {Proceedings of the 2025 {CHI} {Conference} on {Human} {Factors} in {Computing} {Systems}},
	publisher = {Association for Computing Machinery},
	author = {Subramonyam, Hari and Thakkar, Divy and Ku, Andrew and Dieber, Juergen and Sinha, Anoop K.},
	month = apr,
	year = {2025},
	pages = {1--22},
}

@inproceedings{liVibeCodingProduct2026,
	address = {New York, NY, USA},
	series = {{CHIWORK} '26},
	title = {Vibe {Coding} in {Product} {Teams}: {Reconfiguring} {AI}-{Assisted} {Workflows}, {Prototyping}, and {Collaboration}},
	isbn = {979-8-4007-2429-9},
	shorttitle = {Vibe {Coding} in {Product} {Teams}},
	url = {https://dl.acm.org/doi/10.1145/3808045.3808062},
	doi = {10.1145/3808045.3808062},
	urldate = {2026-08-29},
	booktitle = {Proceedings of the 5th {Annual} {Symposium} on {Human}-{Computer} {Interaction} for {Work}},
	publisher = {Association for Computing Machinery},
	author = {Li, Jie and Hou, Youyang and Lin, Laura and Zhu, Ruihao and Cao, Hancheng and El Ali, Abdallah},
	month = jun,
	year = {2026},
	pages = {1--16},
}

@article{stoltermanNatureDesignPractice2008c,
	title = {The {Nature} of {Design} {Practice} and {Implications} for {Interaction} {Design} {Research}},
	volume = {2},
	issn = {09501991},
	number = {1},
	journal = {International Journal of Design},
	author = {Stolterman, Erik},
	year = {2008},
	pages = {55--65},
}

@article{grayCoproducingCuratingDefining2019,
	title = {Co-producing, curating, and defining design knowledge in an online practitioner community},
	volume = {15},
	issn = {1571-0882, 1745-3755},
	url = {https://www.tandfonline.com/doi/full/10.1080/15710882.2018.1563193},
	doi = {10.1080/15710882.2018.1563193},
	language = {en},
	number = {1},
	urldate = {2023-08-01},
	journal = {CoDesign},
	author = {Gray, Colin M. and Kou, Yubo},
	month = jan,
	year = {2019},
	pages = {41--58},
}

@inproceedings{takaffoliGenerativeAIUser2024,
	address = {New York, NY, USA},
	series = {{DIS} '24},
	title = {Generative {AI} in {User} {Experience} {Design} and {Research}: {How} {Do} {UX} {Practitioners}, {Teams}, and {Companies} {Use} {GenAI} in {Industry}?},
	isbn = {979-8-4007-0583-0},
	url = {https://doi.org/10.1145/3643834.3660720},
	doi = {10.1145/3643834.3660720},
	booktitle = {Proceedings of the 2024 {ACM} {Designing} {Interactive} {Systems} {Conference}},
	publisher = {Association for Computing Machinery},
	author = {Takaffoli, Macy and Li, Sijia and Mäkelä, Ville},
	year = {2024},
	pages = {1579--1593},
}

@inproceedings{shuklaCommunicationChallengesReported2024,
	address = {New York, NY, USA},
	series = {{CHI} {EA} '24},
	title = {Communication {Challenges} {Reported} by {UX} {Designers} on {Social} {Media}: {An} {Analysis} of {Subreddit} {Discussions}},
	isbn = {979-8-4007-0331-7},
	shorttitle = {Communication {Challenges} {Reported} by {UX} {Designers} on {Social} {Media}},
	url = {https://dl.acm.org/doi/10.1145/3613905.3650881},
	doi = {10.1145/3613905.3650881},
	urldate = {2024-09-09},
	booktitle = {Extended {Abstracts} of the 2024 {CHI} {Conference} on {Human} {Factors} in {Computing} {Systems}},
	publisher = {Association for Computing Machinery},
	author = {Shukla, Prakash and Naik, Suchismita and Obi, Ike and Bui, Phuong and Parsons, Paul},
	month = may,
	year = {2024},
	pages = {1--6},
}

@article{feredayDemonstratingRigorUsing2006,
	title = {Demonstrating {Rigor} {Using} {Thematic} {Analysis}: {A} {Hybrid} {Approach} of {Inductive} and {Deductive} {Coding} and {Theme} {Development}},
	volume = {5},
	issn = {1609-4069},
	shorttitle = {Demonstrating {Rigor} {Using} {Thematic} {Analysis}},
	url = {https://doi.org/10.1177/160940690600500107},
	doi = {10.1177/160940690600500107},
	number = {1},
	urldate = {2023-04-08},
	journal = {International Journal of Qualitative Methods},
	author = {Fereday, Jennifer and Muir-Cochrane, Eimear},
	year = {2006},
	pages = {80--92},
}

@String{Computing = "Computing" }

@String{Computer = "{IEEE} Computer" }

@String{Springer = "Springer-Verlag" }



\end{document}